\documentclass[prd,aps,twocolumn,nofootinbib,preprintnumbers,superscriptaddress,preprintnumbers,balancelastpage,longbibliography]{revtex4-2}
\usepackage[english]{babel}

\usepackage{amsmath,mathtools,physics,xfrac}
\usepackage[normalem]{ulem}
\usepackage{graphicx}
\usepackage{afterpage}
\usepackage{float}
\usepackage[compatibility=false]{subcaption}
\usepackage{rotating}
\usepackage{multirow}
\usepackage{tabularx}
\usepackage{booktabs}
\usepackage{fancyhdr}
\usepackage[utf8]{inputenc}
\usepackage{theorem}
\usepackage{moreverb}
\usepackage{euscript}
\usepackage{psfrag}
\usepackage{slashed}
\usepackage{mathtools}
\usepackage{makecell}
\usepackage{adjustbox}
\usepackage{dcolumn}
\usepackage{bm}
\usepackage[dvipsnames]{xcolor}
\usepackage{graphics}
\usepackage{hyperref}
\usepackage{lettrine}
\usepackage{amsfonts}
\usepackage[compat=1.1.0]{tikz-feynman}
\tikzset{fd/.style={font=\normalsize, line width=0.6pt}}

\input Zallman.fd

\LettrineTextFont{\itshape}
\hypersetup{
     colorlinks   = true,
     citecolor    = orange,
     urlcolor     = orange,
     linkcolor    = orange
}

\usepackage{ragged2e}

\makeatletter
\long\def\@makecaption#1#2{%
  \par
  \vskip\abovecaptionskip
  \noindent\textbf{#1: }\justifying #2\par
  \vskip\belowcaptionskip
}
\makeatother

\usepackage{color,xcolor}

\definecolor{darkblue}{rgb}{0.0,0.0,0.75}
\definecolor{darkred}{rgb}{0.6,0.0,0}
\definecolor{darkgreen}{rgb}{0.0,0.6,0.}

\newcommand{\Ha}{\mathrm{H}\alpha}

\providecommand{\aap}{Astron. Astrophys.}
\providecommand{\mnras}{Mon. Not. R. Astron. Soc.}

\newcommand\redsout{\bgroup\markoverwith{\textcolor{red}{\rule[0.5ex]{2pt}{0.4pt}}}\ULon}

\begin{document}

\preprint{SLAC-PUB-261207}

\title{Strong Constraints on Evaporating Primordial Black Holes\\ and Sub-GeV Dark Matter with Interstellar H$\alpha$ Emission}

\author{Rebecca~K.~Leane}
\thanks{\href{mailto:rleane@stanford.edu}{rleane@stanford.edu}; \href{http://orcid.org/0000-0002-1287-8780}{0000-0002-1287-8780}
}
\affiliation{SLAC National Accelerator Laboratory, 2575 Sand Hill Rd, Menlo Park, CA 94025, USA}
\affiliation{Kavli Institute for Particle Astrophysics and Cosmology, Stanford University, Stanford, CA 94305, USA}

\author{Gowri Sundaresan}
\thanks{\href{mailto:gowrisun@stanford.edu}{gowrisun@stanford.edu}; \href{https://orcid.org/0000-0003-3417-7739}{0000-0003-3417-7739}
}
\affiliation{SLAC National Accelerator Laboratory, 2575 Sand Hill Rd, Menlo Park, CA 94025, USA}
\affiliation{Department of Physics, Stanford University, Stanford, CA, 94305, USA
}

\date{\today}

\begin{abstract}
Evaporating primordial black holes (PBHs) and many sub-GeV particle dark matter (DM) candidates produce photons and electrons with energies below the X-ray band or in the MeV gap between X-ray and gamma-ray telescopes. We probe these gaps using interstellar gas as the detector, in which the deposited energy makes hydrogen glow in H$\alpha$, its red 656~nm line. Using MUSE/VLT H$\alpha$ observations of the quiescent dwarf galaxy Leo~T, we exclude evaporating PBHs as all of the DM below $\sim1.1\times10^{17}$g, and set the strongest limits on their abundance from $\sim 10^{15}$ to $10^{17}$g. We also set updated and leading model-independent limits on sub-GeV DM annihilation and decay, and apply them to obtain leading sensitivity to sterile neutrinos, Higgs portal scalars, and dark photons in parts of the MeV range. Deeper observations and additional target dwarfs can improve all of these sensitivities substantially.
\end{abstract}

\maketitle

\lettrine{M}{ore than a million light-years away}, a small galaxy drifts in near-total darkness. Its hydrogen gas is wrapped in a sparse population of old, faint stars, and little within it is bright enough to disturb the gas. Left alone, hydrogen is invisible to optical telescopes. Only when something strikes it hard enough to excite or ionize it does it light up, when its electron cascades back down and, in its fall from the third energy level to the second, gives off a red photon at 656~nm. This light, Hydrogen-$\alpha$ ($\Ha$), shines almost everywhere stars are born and gas is disturbed. In this quiet galaxy, it should be absent. If it glows anyway, something unseen may be lighting it.

That something could be dark matter (DM). Many DM candidates inject photons and electrons with energies from the eV to the GeV scale. These include primordial black holes (PBHs) light enough to be evaporating today~\cite{Carr:2020gox,Green:2024bam}, as well as sub-GeV particle DM~\cite{Essig:2022dfa}, such as hidden-sector states connected to the Standard Model (SM) through renormalizable portals~\cite{Battaglieri:2017aum,Alexander:2016aln} and sterile neutrinos tied to the origin of neutrino masses~\cite{Boyarsky:2018tvu,Dasgupta:2021ies}. Searches that detect the injected particles directly have limited reach in this energy range. The particles fall in the MeV gap of gamma-ray telescopes, in soft X-ray bands with large backgrounds, or below the hydrogen ionization threshold, where few searches exist. The constraints that do exist rest on only a few probes with shared systematics, motivating independent tests. 

The gas of galaxies can probe this gap by acting as a calorimeter for the injected energy. DM energy deposition has been constrained from the heating of neutral gas in the Milky Way and dwarf galaxies~\cite{Chivukula:1989cc,Bhoonah:2018wmw,Wadekar:2019mpc,Wadekar:2021qae,Wadekar:2022ymq} and the ionization of molecular clouds~\cite{Prabhu:2022dtm,Blanco:2023bgz,DelaTorreLuque:2025zjt,Perez:2026cqi}. More directly, the optical glow of the gas itself can be observed. DM-injected energy ionizes neutral hydrogen (H), and the subsequent recombination produces H$\alpha$, which has been used to constrain DM in the neutral interstellar medium (ISM) of dwarf galaxies~\cite{Leane:2025ohu}. We recently showed that DM-induced excitation of H also produces H$\alpha$, which extends sensitivity below the ionization threshold and to the smallest injection rates, and used this to set leading limits on axion DM~\cite{Leane:2026ezp}.

\begin{figure}[t]
\centering
\includegraphics[width=\columnwidth]{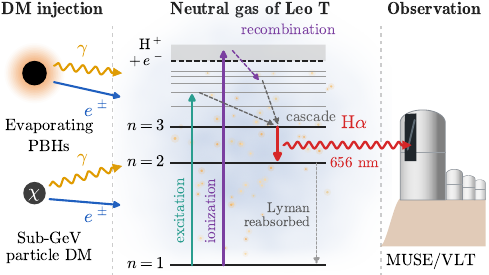}
\caption{Schematic of DM-induced H$\alpha$ emission. Photons and electrons from evaporating primordial black holes (PBHs) or sub-GeV particle DM excite or ionize hydrogen in the neutral gas of the Leo~T galaxy. The resulting cascade through $n=3$ can produce H$\alpha$ at 656~nm, detectable by MUSE/VLT.}
\vspace{-2mm}
\label{fig:schematic}
\end{figure}

Because the signal appears at a fixed atomic wavelength, a single H$\alpha$ measurement can test any DM candidate that injects photons or electrons. The DM model enters only through the injected spectra, while the conversion of their energy into H$\alpha$ is set by atomic physics and the target gas. In this work, we exploit this generality. We cast the formalism of Refs.~\cite{Leane:2025ohu,Leane:2026ezp} in a form valid for arbitrary injection spectra, and compute the H$\alpha$ yields for photons and electrons which apply to any source (Sec.~\ref{sec:formalism}). Applying these to MUSE/VLT observations of Leo~T~\cite{Vaz_2023}, the quiet dwarf galaxy with which we began, we
(i) exclude evaporating PBHs as all of the DM for PBH masses of $M_{\rm PBH}\lesssim1.1\times10^{17}$~g, with the strongest limits on their abundance for $\sim 10^{15}\lesssim M_{\rm PBH}\lesssim 10^{17}$~g (Sec.~\ref{sec:pbh});
(ii) update model-independent limits on sub-GeV particle DM annihilation and decay to include excitation (Sec.~\ref{sec:modelindep}); and
(iii) constrain sterile neutrino, Higgs portal scalar, and dark photon DM (Sec.~\ref{sec:models}).
In each of the cases above, we also project the reach of next-generation optical spectroscopy with multiple dwarf galaxies.

\section{Dark Matter Energy Injection and Interstellar H$\alpha$ Emission}
\label{sec:formalism}

\subsection{H$\alpha$ Production via Excitation and Ionization}
\label{sec:formalism:production}

Energy deposited in neutral H produces H$\alpha$ through excitation or ionization, which we summarize following Ref.~\cite{Leane:2026ezp}.

In the excitation channel, a photon or electron, $k\in\{\gamma,e\}$, of energy $E_k$ can excite H from $1s$ to $n\ell$ with cross section $\sigma^k_{1s\to n\ell}(E_k)$. Photoexcitation populates only $np$ states and peaks on the Lyman-series lines, while electron impact can populate any $\ell$. Since Leo~T is optically thick to Lyman photons, $np\to1s$ decays are reabsorbed and each excitation is recycled until it decays through a non-Lyman channel. With $P_{\rm H\alpha}(n\ell)$ the probability that the cascade from $n\ell$ contains a $3\to2$ transition, the H$\alpha$ probability per excitation is
\begin{equation}
P^k_{\rm H\alpha}(E_k) = \frac{\sum_{n\ell}\sigma^k_{1s\to n\ell}(E_k)\,P_{\rm H\alpha}(n\ell)}{\sum_{n\ell}\sigma^k_{1s\to n\ell}(E_k)} .
\label{eq:PHa_avg}
\end{equation}
We compute $P_{\rm H\alpha}(n\ell)$ by following the radiative cascade with electric-dipole Einstein coefficients~\cite{NIST_ASD}. The photoexcitation cross sections are built from oscillator strengths~\cite{NIST_ASD} with  naturally and thermally broadened line profiles, and the electron-impact cross sections are taken from the convergent close-coupling database~\cite{CCCDatabase}. Additional details are given in Appendix~\ref{app:yields}.

In the ionization channel, a photon or electron above $I_{\rm H}=13.6$~eV ionizes H, and H$\alpha$ is produced when the H$^+$ recombines. The same optical depth that recycles Lyman photons in the excitation channel also reabsorbs both the Lyman-series photons and the ionizing photons emitted by recombinations directly to $1s$. Each recombination therefore effectively cascades to $n=2$, the standard Case-B approximation~\cite{2006agna.book.....O}, in which a fraction $f_{\rm H\alpha}\simeq0.46$ of recombinations yield H$\alpha$. Because this requires recombination, the ionization channel carries an equilibration factor $f_{\rm eq}\leq1$, the fraction of the equilibrium recombination rate reached over the quiescent lifetime of the gas, which depends on the total DM-induced ionization rate from all injected species (see Appendix~\ref{app:feq}). It is close to unity except at the lowest ionization rates, where excitation dominates.

\subsection{H$\alpha$ Yields for Injected Electrons and Photons}
\label{sec:formalism:deposition}

We define $f^{\rm H\alpha}_{{\rm exc},k}(E_k)$ and $f^{\rm H\alpha}_{{\rm ion},k}(E_k)$ as the fractions of an injected particle's kinetic energy that emerge as H$\alpha$ within the observing aperture $A$, via excitation and ionization. For ionization, this is the yield before applying the recombination equilibration factor $f_{\rm eq}$ (see Appendices~\ref{app:feq} and \ref{app:inputs}).

\subsubsection{Electrons}

The H$\alpha$ efficiency of electrons is the number of H$\alpha$ photons produced per unit electron energy deposited collisionally in the gas,
\begin{equation}
\varepsilon_{{\rm ion},e} = \frac{f_{\rm H\alpha}\,f^{\rm H}_{\rm ion}(E_e)}{I_{\rm H}} , \quad
\varepsilon_{{\rm exc},e} = \frac{P^e_{\rm H\alpha}(E_e)\,f^{\rm H}_{\rm exc}(E_e)}{E^e_{\rm exc}(E_e)} .
\label{eq:eps}
\end{equation}
Here $f^{\rm H}_{\rm ion}$ and $f^{\rm H}_{\rm exc}$ are the fractions of an electron's energy deposited into H ionization and excitation as it slows down in a mixed H/He gas, which depend on $E_e$ and on the ambient ionization fraction $x_e$, and which we take from Monte Carlo calculations~\cite{Furlanetto_2010}. Dividing by the energy cost per event gives the number of ionizations and excitations. Each ionization costs $I_{\rm H}$ and yields H$\alpha$ with probability $f_{\rm H\alpha}$, while each excitation costs on average
\begin{equation}
E^e_{\rm exc}(E_e) = \frac{\sum_{n\ell}\sigma^e_{1s\to n\ell}(E_e)\,\Delta E_{1s\to n\ell}}{\sum_{n\ell}\sigma^e_{1s\to n\ell}(E_e)} ,
\label{eq:Eexc}
\end{equation}
where $\Delta E_{1s\to n\ell}$ is the energy of the $1s\to n\ell$ transition, and yields H$\alpha$ with probability $P^e_{\rm H\alpha}$ from Eq.~\eqref{eq:PHa_avg}.

Injected electrons can travel farther than the aperture size before stopping, so only part of their energy is deposited within $A$. We use the two-zone transport model of Ref.~\cite{Leane:2025ohu}, summarized in Appendix~\ref{app:transport}, which gives the fraction $F_A(E_e)$ of electron power injected throughout the gas core of the galaxy that is deposited collisionally within $A$. The electron yields are then
\begin{equation}
f^{\rm H\alpha}_{x,e}(E_e) = F_A(E_e)\,E_{\rm H\alpha}\,\varepsilon_{x,e}(E_e) , \ x\in\{{\rm exc},{\rm ion}\} ,
\label{eq:f_e}
\end{equation}
with $E_{\rm H\alpha}=1.89$~eV.

\subsubsection{Photons}

Injected photons can instead escape the gas without interacting. A fraction $P_{\rm abs}(E_\gamma)=1-e^{-\tau(E_\gamma)}$ of the photon energy is absorbed in the gas, with optical depth
\begin{equation}
\tau(E_\gamma) = \rho_{\rm gas}\,\ell_{\rm gas}\sum_{i\in\{{\rm H,He}\}} w_i \left(\frac{\mu_{\rm en}}{\rho}\right)_{\!i}(E_\gamma) ,
\label{eq:tau}
\end{equation}
where $\rho_{\rm gas}$ and $\ell_{\rm gas}$ are the gas density and photon path length, and $w_i$ and $(\mu_{\rm en}/\rho)_i$ are the mass fraction and mass energy-absorption coefficient of species $i$. Below $I_{\rm H}$, only photoexcitation contributes, $(\mu_{\rm en}/\rho)_{\rm H}=\sum_{n\ell}\sigma^\gamma_{1s\to n\ell}/m_{\rm H}$. Above it we use tabulated coefficients~\cite{HubbellSeltzer_XAAMDI_2004,CXRO:atten2,1990A&A...237..267B}. An absorbed photon produces H$\alpha$ in two ways, directly through the excitation or ionization it causes, and, above threshold, through the photoelectron it releases, which then deposits its energy with the efficiencies of Eq.~\eqref{eq:eps}. With $f_i=w_i(\mu_{\rm en}/\rho)_i/\sum_j w_j(\mu_{\rm en}/\rho)_j$ the fraction of absorptions on species $i$, the photon yields are
\begin{align}
f^{\rm H\alpha}_{{\rm ion},\gamma} &= P_{\rm abs}\frac{E_{\rm H\alpha}}{E_\gamma}\Big[f_{\rm H\alpha}\Theta(E_\gamma-I_{\rm H}) + \mathcal{S}_{\rm ion}(E_\gamma)\Big] , \label{eq:fion_gamma}\\
f^{\rm H\alpha}_{{\rm exc},\gamma} &= P_{\rm abs}\frac{E_{\rm H\alpha}}{E_\gamma}\Big[P^\gamma_{\rm H\alpha}(E_\gamma)\Theta(I_{\rm H}-E_\gamma) + \mathcal{S}_{\rm exc}(E_\gamma)\Big] , \label{eq:fexc_gamma}
\end{align}
where the secondary contributions from the photoelectrons  are
\begin{equation}
\mathcal{S}_x(E_\gamma) = \sum_{I_i<E_\gamma} f_i(E_\gamma)\,(E_\gamma-I_i)\,\varepsilon_{x,e}(E_\gamma-I_i) ,
\label{eq:secondary}
\end{equation}
with $I_{\rm He}=24.6$~eV. The first terms in Eqs.~\eqref{eq:fion_gamma} and~\eqref{eq:fexc_gamma} count the direct contribution, one H ionization per photon absorbed above threshold, including He photoionization followed by He recombination photons that ionize H, and direct photoexcitation below threshold. The second terms count ionization and excitation by the resulting photoelectrons.

\subsection{H$\alpha$ Flux from a General Injection Spectrum}
\label{sec:formalism:flux}

Dark matter injects photons ($k=\gamma$) or electrons and positrons ($k=e$) at a rate $d\dot n_k/dE_k(\mathbf r)$ per unit volume, time, and kinetic energy. The resulting H$\alpha$ flux within the aperture $A$ is
\begin{align}\label{eq:master}
F_{\rm H\alpha}[A] = \frac{1}{4\pi}\sum_{k\in\{\gamma,e\}} &\int_{A_k}\! d\Omega \int_{\rm los}\! d\ell \int\! dE_k\; E_k\, \frac{d\dot n_k}{dE_k} \\
&\times\Big[ f^{\rm H\alpha}_{{\rm exc},k}(E_k) + f^{\rm H\alpha}_{{\rm ion},k}(E_k)\, f_{\rm eq} \Big] .\nonumber
\end{align}
For photons the spatial integral runs over the aperture, $A_\gamma=A$. For electrons it runs over the full gas core, $A_e=$~core, and the fraction of their power deposited within $A$ enters through $F_A(E_e)$ in Eq.~\eqref{eq:f_e}.

Eq.~\eqref{eq:master} separates the source, which enters only through $d\dot n_k/dE_k$, from the atomic physics and target, which enter only through the bracket. For all sources we consider, the injection factorizes as $d\dot n_k/dE_k=\mathcal{N}(\mathbf r)\,dN_k/dE_k$, where $\mathcal{N}$ is the rate of injection events per unit volume and $dN_k/dE_k$ is the spectrum per event. The flux then reduces to
\begin{equation}
F_{\rm H\alpha}[A] = \frac{1}{4\pi}\sum_k \mathcal{G}_k[A] \int dE_k\, E_k\,\frac{dN_k}{dE_k}\, \mathcal{Y}_k(E_k) ,
\label{eq:factorized}
\end{equation}
where $\mathcal{Y}_k \equiv f^{\rm H\alpha}_{{\rm exc},k} + f^{\rm H\alpha}_{{\rm ion},k}\,f_{{\rm eq}}$ is the total H$\alpha$ yield, and
\begin{equation}
\mathcal{G}_k[A] \equiv \int_{A_k}\! d\Omega \int_{\rm los}\! d\ell\; \mathcal{N}(\mathbf r)
\label{eq:Gk}
\end{equation}
is the integrated event rate along the line of sight. When the injection rate scales linearly with the DM density, as for decaying DM and PBHs, $\mathcal{G}_k$ is proportional to the $D$-factor, and when it scales quadratically, as for annihilating DM, to the $J$-factor, where
\begin{equation}
D[A]\equiv\int_A\! d\Omega\int_{\rm los}\! d\ell\,\rho_{\rm DM} , \qquad
J[A]\equiv\int_A\! d\Omega\int_{\rm los}\! d\ell\,\rho_{\rm DM}^2 .
\label{eq:DJ}
\end{equation}
We give $\mathcal{N}$, $dN_k/dE_k$, and the resulting $\mathcal{G}_k$ for PBHs in Sec.~\ref{sec:pbh} and for particle DM in Sec.~\ref{sec:modelindep}.

\subsection{H$\alpha$ Yields in Leo~T}
\label{sec:formalism:yields}

We apply this framework to Leo~T, a faint, gas-rich, DM-dominated dwarf galaxy about 420~kpc away with negligible present-day star formation~\cite{Irwin:2007jz,Adams_2018,Vaz_2023}. We conservatively take the gas core to be its warm neutral medium (WNM), and bracket the uncertain inner DM profile with cuspy NFW and cored Burkert profiles (see Appendix~\ref{app:inputs} for DM-profile inputs and WNM details).

\begin{figure*}[t]
\centering
\includegraphics[width=0.49\textwidth, keepaspectratio]{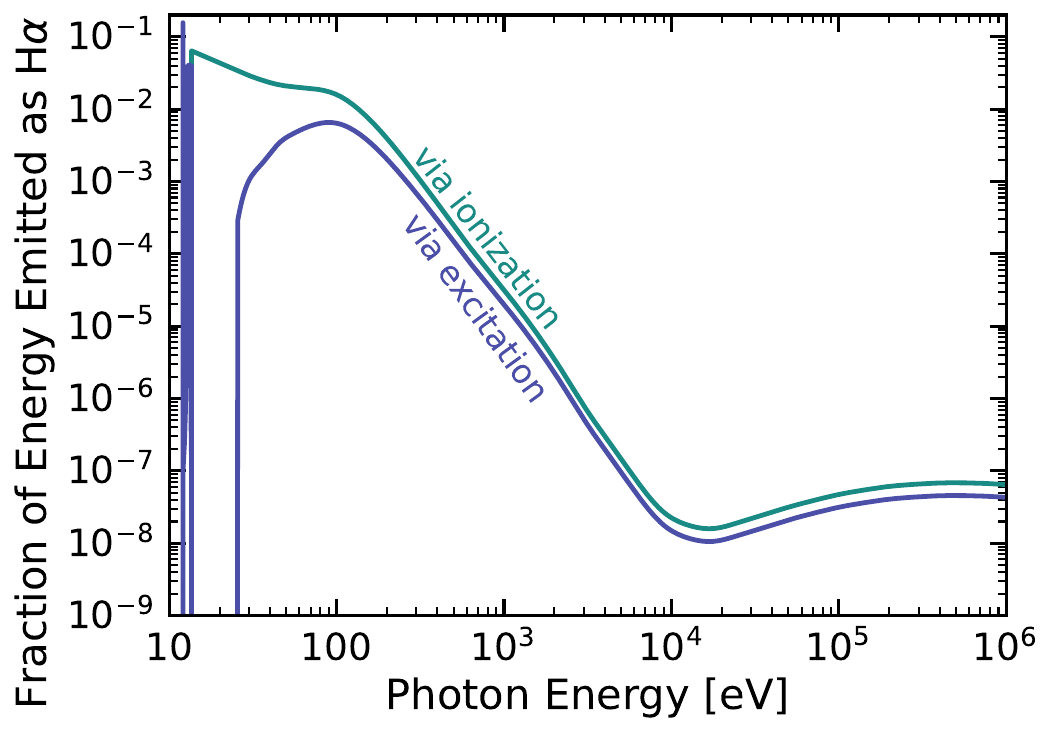}
\includegraphics[width=0.49\textwidth, keepaspectratio]{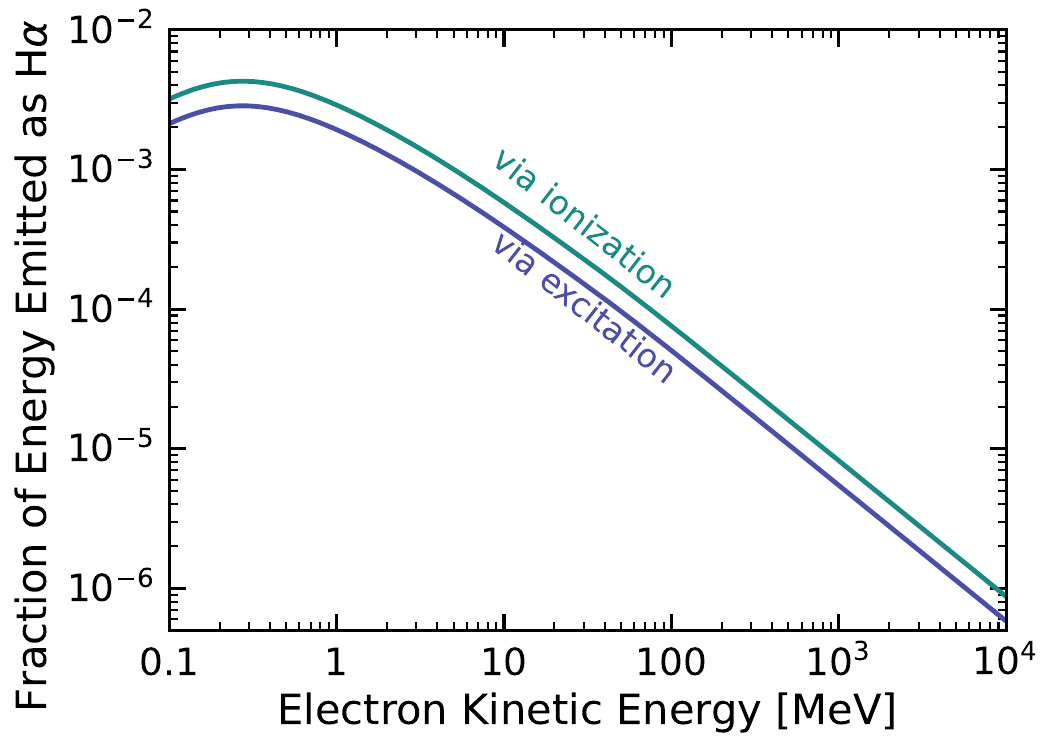}
\caption{Fraction of injected kinetic energy that emerges as H$\alpha$ in the MUSE aperture of Leo~T, via excitation ($f^{\rm H\alpha}_{{\rm exc},k}$) and ionization ($f^{\rm H\alpha}_{{\rm ion},k}$), for injected photons ($k=\gamma$, left) and electrons ($k=e$, right). Narrow features below $13.6$~eV are Lyman-series resonances. Electron transport in the right plot assumes a Burkert profile and DM decay.}
\label{fig:yields}
\end{figure*}

Figure~\ref{fig:yields} shows the resulting yields. For photons below $I_{\rm H}$, H$\alpha$ arises only from photoexcitation, centered around the narrow Lyman-series resonances from Ly-$\beta$ to the ionization threshold (see the Supplemental Material of Ref.~\cite{Leane:2026ezp} for a zoom in of the $\Ha$ yield in this resonance region). Just above $I_{\rm H}$, ionization dominates. 
Excitation is initially suppressed, since the photoelectrons carry too little energy to excite H to $n\geq3$. Once the photon energy exceeds $I_{\rm H}+12.09~{\rm eV}=25.69$~eV, photoelectrons from H can excite $n\geq3$, and above $I_{\rm He}+12.09~{\rm eV}\simeq36.7$~eV so can those from He. Excitation via secondary photoelectrons then grows with photon energy and peaks near 100~eV, where it remains sub-dominant to ionization.
Above a few hundred eV, both yields fall steeply as the photoabsorption cross section drops and Leo~T becomes transparent, reaching $\sim10^{-8}$ near 10~keV. Above a few tens of keV, Compton scattering takes over, and the yields rise again to a broad maximum near the MeV scale, tracking the energy-absorption coefficient, before Klein-Nishina suppression sets in.

For the $3p$ resonance the only H$\alpha$-producing decay is $3p\to2s$, so the H$\alpha$ photon carries the detuning of the absorbed photon, and we count it only within the $\pm7.7$~\AA\ window of the MUSE analysis~\cite{Vaz_2023}. Between resonances, photons scattered back to $1s$ largely escape rather than being reabsorbed, so our limits there are approximate and may be overestimated by up to a factor of a few in the injection rate~\cite{Leane:2026ezp}; however this is only relevant in the tiny regions between excitation resonances, and does not affect any results above ionization thresholds.

For electrons in Fig.~\ref{fig:yields}, the number of H$\alpha$ photons produced per unit of collisionally deposited energy, $\varepsilon_{x,e}$, is nearly energy independent at these energies~\cite{Furlanetto_2010}, so the shape of the yields follows the transport factor $F_A(E_e)$. Since only $f_A \simeq 0.08$ of the electron power is injected within the aperture, the yields first rise as electrons born in the surrounding WNM diffuse into the aperture before stopping, peaking at a few hundred keV. At higher energies, electrons increasingly escape the aperture or lose their energy radiatively before depositing it collisionally, and the yields fall.

\subsection{Leo~T Observations and Projections}
\label{sec:formalism:data}

MUSE/VLT spectroscopy of the central $1'\times1'$ field of Leo~T finds no extended H$\alpha$ emission, giving an aperture-integrated 95\%~C.L. limit $F^{\rm lim}_{\rm H\alpha}=7.8\times10^{-18}~{\rm erg\,s^{-1}\,cm^{-2}}$~\cite{Leane:2025ohu,Vaz_2023}, which we require the flux of Eq.~\eqref{eq:factorized} not to exceed. Dust extinction or other attenuation is negligible for detection from Leo T~\cite{Leane:2025ohu}.

For illustrative projections, we will also consider ELT/HARMONI observations of ten Leo~T-like dwarfs, with a factor-of-five improvement in flux sensitivity relative to MUSE, motivated by the expected $\sim25\times$ gain in observing speed~\cite{HARMONI_Performance_Oxford}. These projections are representative rather than optimized, and a dedicated forecast should account for HARMONI's smaller field of view and target-to-target variation in gas and DM distributions.

\section{Primordial Black Holes}
\label{sec:pbh}

PBHs are among the most minimal DM candidates. They require no new particles, only large density fluctuations in the early Universe, and depending on their mass can make up all or part of the DM~\cite{Carr:2020xqk,Carr:2021bzv,Escriva:2022duf,Green:2024bam,Carr:2026hot}. Across most of the possible mass range, PBHs are already excluded as making up all of the DM, except for an asteroid-mass window from roughly $10^{17}$ to $10^{22}$~g~\cite{Carr:2020gox,Green:2024bam}. The lower edge of this window is set by Hawking radiation~\cite{Hawking:1974rv,Hawking:1975vcx}. PBHs lighter than about $5\times10^{14}$~g would have fully evaporated by today under standard evaporation, although the memory-burden effect may allow lighter PBHs to survive~\cite{Dvali:2020wqi,Alexandre:2024nuo}, while those of $\sim10^{15}$--$10^{17}$~g are still evaporating, emitting photons and electrons at MeV energies. Searches for this emission therefore test both whether PBHs can be the DM and whether black holes radiate, a prediction never yet observed.

\subsection{Hawking Evaporation Spectra}
\label{sec:pbh:spectra}

Black holes are not perfectly black. Quantum fields near the event horizon are excited by the black hole's gravity, so that a distant observer sees a steady flux of particles with a thermal spectrum, at a temperature set by the surface gravity of the horizon. Smaller black holes have stronger gravity at their horizon, and are therefore hotter. For a non-rotating (Schwarzschild) PBH, the temperature is~\cite{Hawking:1974rv,Hawking:1975vcx,Arbey:2019mbc}
\begin{equation}
T_{\rm PBH} = \frac{1}{8\pi G_N M_{\rm PBH}} \simeq 1.06~{\rm MeV}\left(\frac{10^{16}\,{\rm g}}{M_{\rm PBH}}\right) .
\label{eq:THawking}
\end{equation}
A PBH radiates every particle species lighter than about $T_{\rm PBH}$, with a nearly thermal spectrum that peaks at energies of a few times $T_{\rm PBH}$. The spectrum deviates from a blackbody because the emitted particles must cross a potential barrier around the horizon, which suppresses emission at energies below $T_{\rm PBH}$. Higher-spin particles must carry more angular momentum and face a higher barrier, so the suppression is stronger for photons than for $e^\pm$ and neutrinos. Across the mass range we consider, $T_{\rm PBH}$ falls from about 10~MeV at $10^{15}$~g to about 0.1~MeV at $10^{17}$~g. Photons, neutrinos, and gravitons are emitted directly at all of these masses. Emission of $e^\pm$ instead requires $E\geq m_e$, and is Boltzmann suppressed by roughly $e^{-m_e/T_{\rm PBH}}$, so it falls off exponentially for $M_{\rm PBH}\gg2\times10^{16}$~g, where $T_{\rm PBH}\ll m_e$. Quantitatively, the primary emission rate of species $i$ per unit energy is~\cite{Page:1976df,MacGibbon:1990zk,Arbey:2019mbc}
\begin{equation}
\frac{d^2N_i}{dt\,dE} = \frac{1}{2\pi}\sum_{\rm dof}\frac{\Gamma_i(E,M_{\rm PBH})}{e^{E/T_{\rm PBH}}-(-1)^{2s_i}} \, \Theta(E-m_i),
\label{eq:primary}
\end{equation}
where $\Gamma_i$ is the greybody factor summed over angular-momentum modes, $s_i$ is the particle spin, $E$ is the Hawking radiation energy, the sum runs over internal degrees of freedom, and $\Theta(E-m_i)$ encodes the kinematic shutoff when the particle's rest mass is greater than the emission energy \cite{Arbey:2019mbc, Auffinger:2022khh}. Decays and hadronization of unstable primaries produce secondary photons and $e^\pm$, with spectrum
\begin{equation}
\frac{d^2N_j}{dt\,dE} = \int_0^\infty\! dE'\sum_i {\rm Br}_{i\to j}(E',E)\,\frac{d^2N_i}{dt\,dE'} ,
\label{eq:secondary_pbh}
\end{equation}
where ${\rm Br}_{i\to j}(E',E)$ is the differential branching ratio for a primary of energy $E'$ to produce species $j$ at energy $E$~\cite{MacGibbon:1990zk,Arbey:2019mbc}. To generate spectra, we use \textsc{BlackHawk} v3.0~\cite{Arbey:2019mbc,Arbey:2021ysg} with \textsc{Hazma} for low-energy secondary spectra~\cite{Coogan:2019qpu}.

We consider non-rotating PBHs, appropriate for PBHs formed during radiation domination, which are expected to have small spins~\cite{Chiba:2017rvs,Mirbabayi:2019uph,DeLuca:2019buf}. Spin generally enhances Hawking emission and has been found to strengthen $e^\pm$-based limits~\cite{Dasgupta:2019cae}, so we expect this choice to be conservative. We consider emission of Standard Model particles and gravitons only, and neglect the memory-burden effect since PBHs in the mass range we study are not expected to have entered the memory-burdened phase~\cite{Dvali:2024pbhmemory,Thoss:2024hsr}.

\subsection{H$\alpha$ Flux from Evaporating PBHs}
\label{sec:pbh:flux}

We take a monochromatic population of PBHs of mass $M_{\rm PBH}$, making up a fraction $f_{\rm PBH}$ of the DM, and distributed like the DM, $\rho_{\rm PBH}=f_{\rm PBH}\,\rho_{\rm DM}$. Extended mass functions generally give stronger limits on $f_{\rm PBH}$~\cite{Carr:2026hot}. Each black hole is a continuous source, so the event rate density in Eq.~\eqref{eq:factorized} is the PBH number density, and the spectrum per event is the emission rate per black hole,
\begin{equation}
\mathcal{G}_k[A] = \frac{f_{\rm PBH}\,D[A_k]}{M_{\rm PBH}} , \qquad \frac{dN_k}{dE_k}\to\frac{d^2N_k}{dt\,dE_k} ,
\label{eq:G_pbh}
\end{equation}
where $D$ is the $D$-factor of Eq.~\eqref{eq:DJ}, and $d^2N_k/dt\,dE_k$ is the sum of primary and secondary emission, Eqs.~\eqref{eq:primary} and~\eqref{eq:secondary_pbh}, evaluated at $E = E_k + m_e$ for $e^\pm$ since $E_k$ here denotes kinetic rather than total energy.

The spectra are broad, so unlike the monoenergetic injection from two-body particle DM decays and annihilations, the H$\alpha$ flux samples the yields over a wide energy range. Across the mass range we constrain, the signal is driven by $e^\pm$, which deposit their energy efficiently in the gas, while MeV photons largely escape.

\begin{figure}[t]
\centering
\includegraphics[width=\columnwidth]{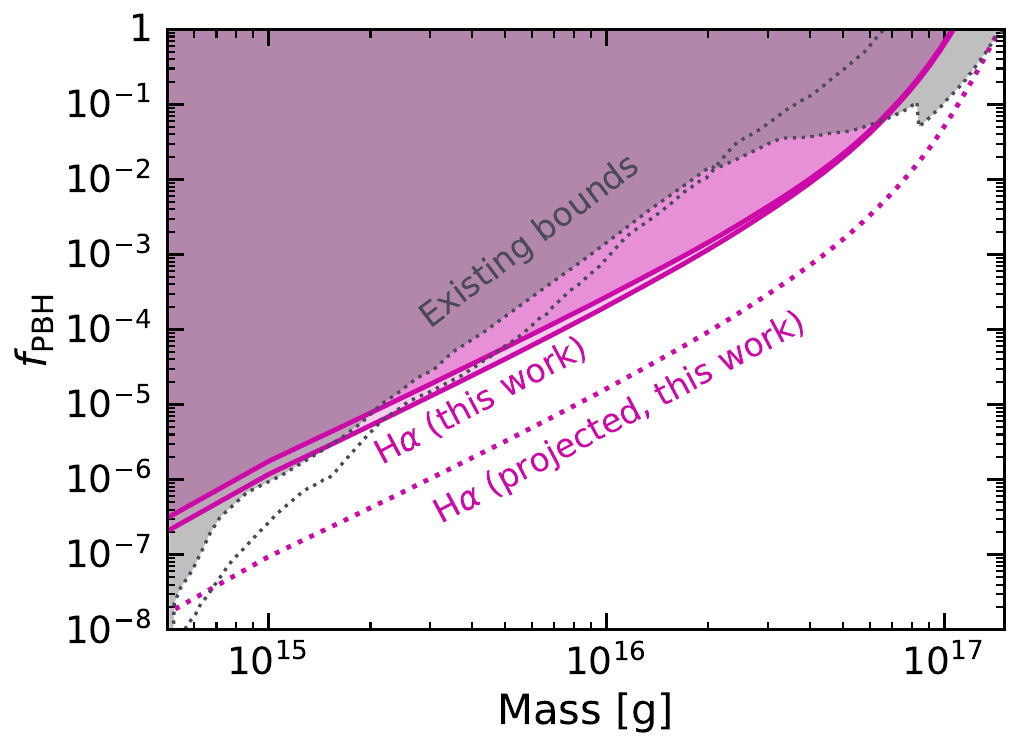}
\caption{95\%~C.L. limits on the fraction of DM in PBHs, $f_{\rm PBH}$, from H$\alpha$ produced by the photons and electrons of Hawking evaporation, using MUSE/VLT $\Ha$ observations of Leo~T (solid, for NFW and Burkert profiles) and illustrative ELT/HARMONI projections (dotted). Existing limits are also shown (see text).}
\label{fig:pbh}
\end{figure}

\subsection{Constraints on the PBH Dark Matter Fraction}
\label{sec:pbh:limits}

Figure~\ref{fig:pbh} shows our 95\%~C.L. limits on $f_{\rm PBH}$. Using MUSE/VLT observations of Leo~T, we exclude PBHs as all of the DM for $M_{\rm PBH}\lesssim1.1\times10^{17}$~g, and set the strongest limits on $f_{\rm PBH}$ for $\sim 10^{15}\lesssim M_{\rm PBH}\lesssim 10^{17}$~g. We show results for NFW and Burkert profiles. The shape of the limit follows from the Hawking spectrum. The power radiated by each PBH scales as $M_{\rm PBH}^{-2}$, and the number of PBHs for a fixed DM density as $M_{\rm PBH}^{-1}$, so for a fixed H$\alpha$ yield the limit on $f_{\rm PBH}$ would scale as $M_{\rm PBH}^{3}$. Below about $10^{16}$~g, our limit rises more slowly than this, since heavier PBHs emit $e^\pm$ at lower energies, where their H$\alpha$ yields are larger (Fig.~\ref{fig:yields}). Above a few $\times10^{16}$~g, it rises more steeply, as $e^\pm$ emission becomes Boltzmann suppressed.

These results test the lower edge of the asteroid-mass window with systematics independent of existing searches. The limits depend only on the gas and DM content of a single, well-characterized dwarf, and not on Galactic or extragalactic backgrounds or on the transport of cosmic rays through the Milky Way. Below $10^{17}$~g, where PBHs could still make up a subdominant fraction of the DM, they are the strongest limits. Illustrative ELT/HARMONI projections extend the sensitivity to PBHs as all of the DM to $M_{\rm PBH}\simeq1.5\times10^{17}$~g, and deeper spectroscopy of additional dwarfs could probe further into the window.

The shaded region of Fig.~\ref{fig:pbh} shows the strongest existing bounds, from the CMB~\cite{Cang:2021owu,Auffinger:2022khh}, the extragalactic gamma-ray background~\cite{Carr:2009jm,Carr:2020gox}, INTEGRAL~\cite{Laha:2020ivk}, the Galactic 511~keV positron annihilation rate~\cite{DeRocco:2019fjq, Laha:2019ssq}, and the cosmic X-ray background (CXB)~\cite{Iguaz:2021irx}. Ref.~\cite{Tan:2024nbx} reports a CXB limit extending to higher masses, however we were unable to reproduce it with their inputs. The extragalactic gamma-ray limit of Ref.~\cite{Cholis:2026wug}, which relies on subtracting modeled astrophysical contributions, is shown unshaded. The 511~keV limits are one order of magnitude weaker than ours at $\sim 2 \times 10^{16}$~g, but become stronger than our $\Ha$ limits at $\sim 7 \times 10^{16}$~g, reaching PBHs as all of DM near $1.2\times10^{17}$~g,
while the CXB limit of Ref.~\cite{Iguaz:2021irx} extends this to about $1.5\times10^{17}$~g. Further limits come from Voyager~1 $e^\pm$ data~\cite{Boudaud:2018hqb}, AMS-02 positrons~\cite{Huang:2024xap, Su:2024hrp}, Galactic synchrotron emission~\cite{Du:2026gks}, the 511~keV line morphology~\cite{DelaTorreLuque:2024qms}, the ionization of Galactic clouds~\cite{Perez:2026cqi}, and heating of the Leo~T gas~\cite{Kim:2020ngi, Laha:2020vhg}. Some of these depend more strongly on the transport of $e^\pm$ through the Galaxy or on uncertain cloud properties~\cite{Farrar:2019qrv}. Under conservative choices for these inputs, such as propagation models without diffusive reacceleration, they are either weaker than ours or not available, and we refer the reader to those works for details.

\section{Model-Independent Constraints on Sub-GeV Particle Dark Matter}
\label{sec:modelindep}

For particle DM of mass $m_\chi$ that decays with lifetime $\tau_\chi$ or annihilates with cross section $\langle\sigma v\rangle$, the event rate density is $\mathcal{N}=\rho_{\rm DM}/(m_\chi\tau_\chi)$ or $\mathcal{N}=\langle\sigma v\rangle\rho_{\rm DM}^2/(2m_\chi^2)$, where we assume self-conjugate DM. Inserting these into Eq.~\eqref{eq:Gk} gives
\begin{equation}
\mathcal{G}_k[A] =
\begin{cases}
\dfrac{D[A_k]}{m_\chi\tau_\chi} , & \text{(decay)}\\[2ex]
\dfrac{\langle\sigma v\rangle\,J[A_k]}{2m_\chi^2} , & \text{(annihilation)}
\end{cases}
\label{eq:G_particle}
\end{equation}
with $D$ and $J$ from Eq.~\eqref{eq:DJ}.

For two-body final states, $dN_k/dE_k=2\,\delta(E_k-\bar E_k)$. For decay, the injected energies are $\bar E_\gamma=m_\chi/2$ and $\bar E_e=m_\chi/2-m_e$, and for annihilation they are $\bar E_\gamma=m_\chi$ and $\bar E_e=m_\chi-m_e$.

\begin{figure*}[tp]
\centering
\includegraphics[width=0.49\textwidth]{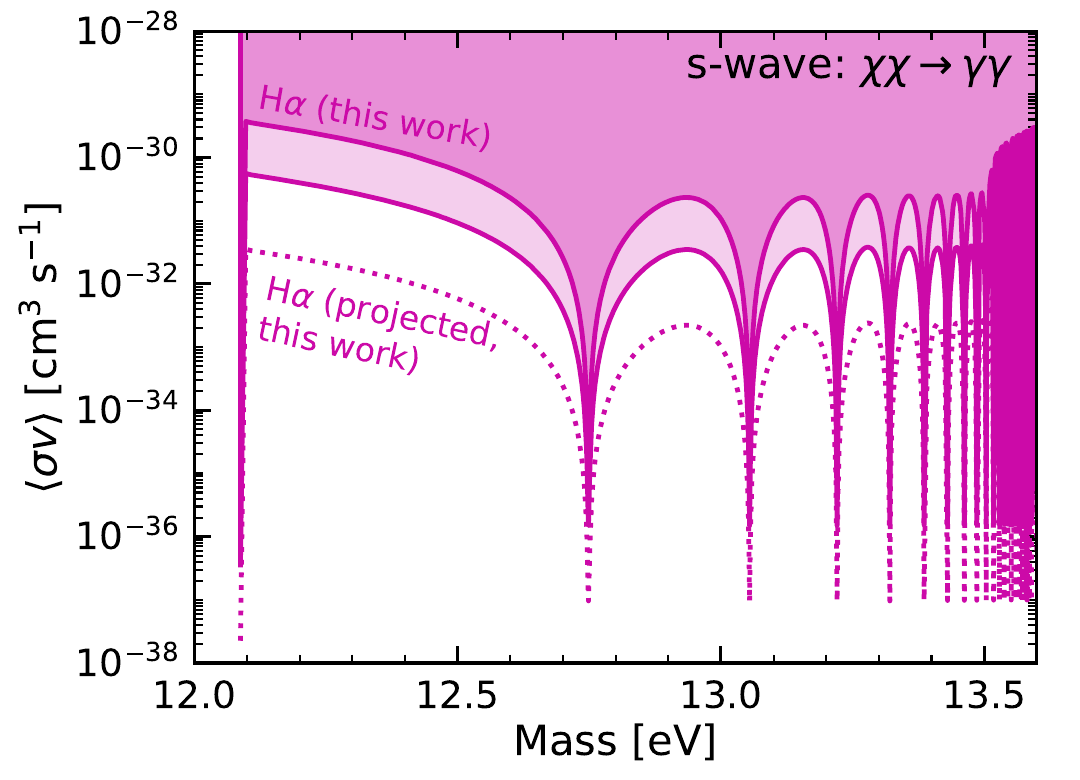}
\includegraphics[width=0.49\textwidth]{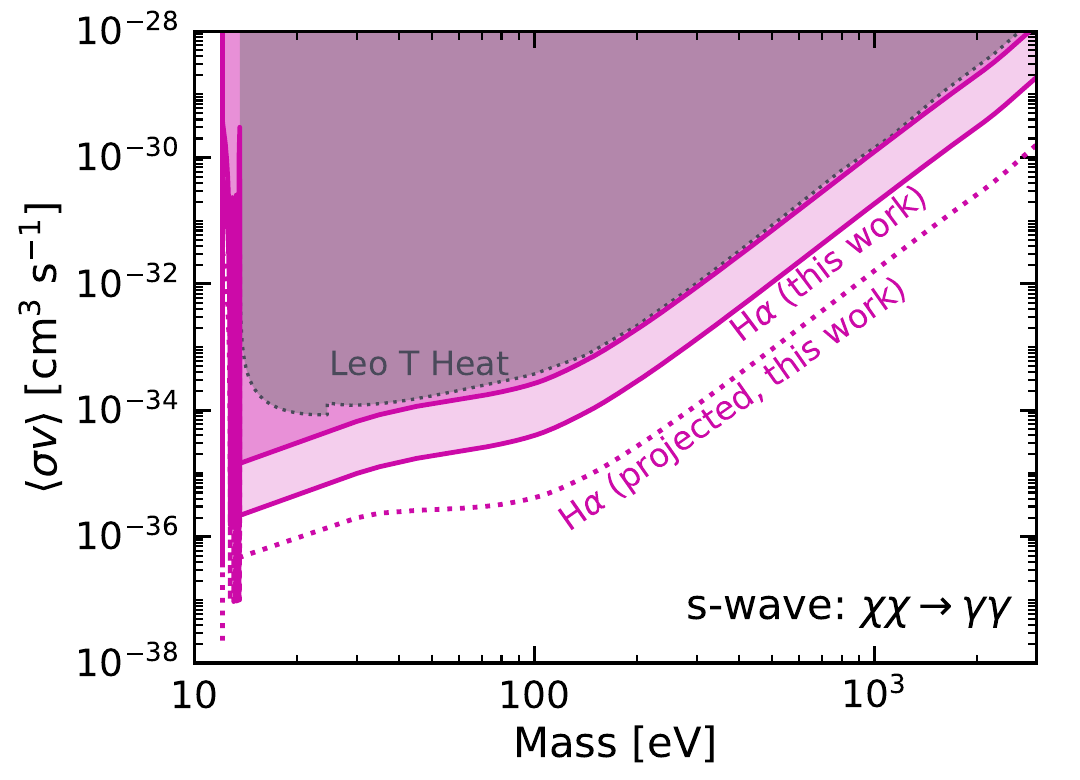}\\[4pt]
\includegraphics[width=0.49\textwidth]{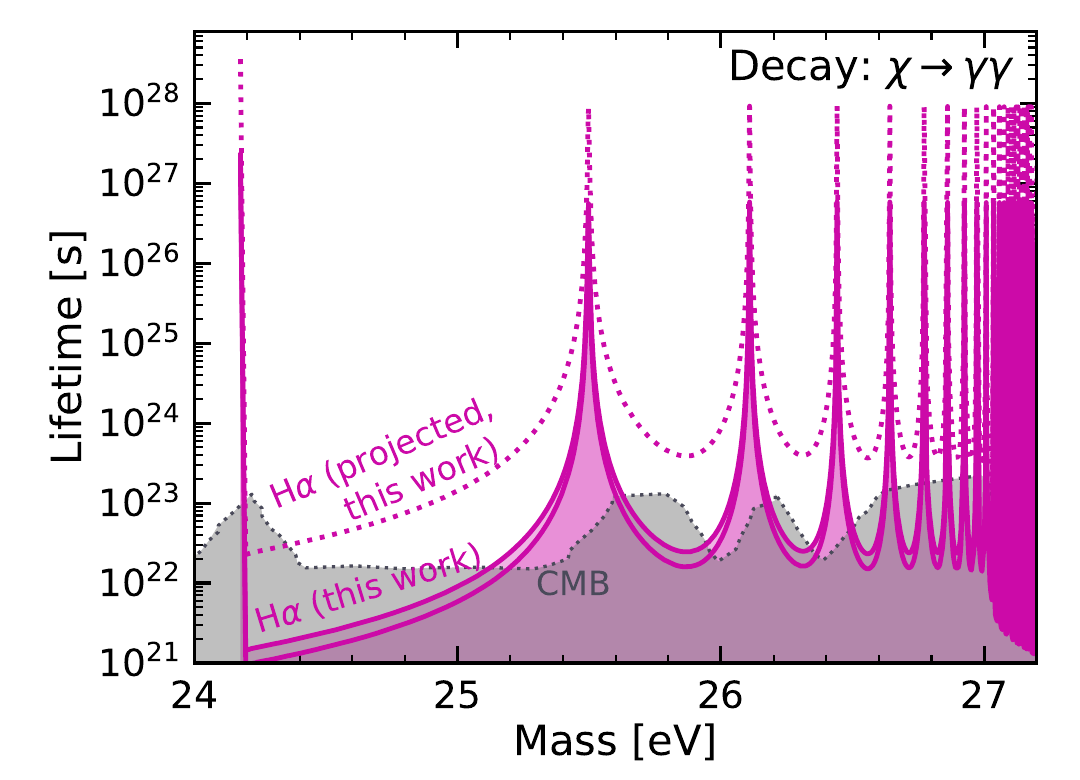}
\includegraphics[width=0.49\textwidth]{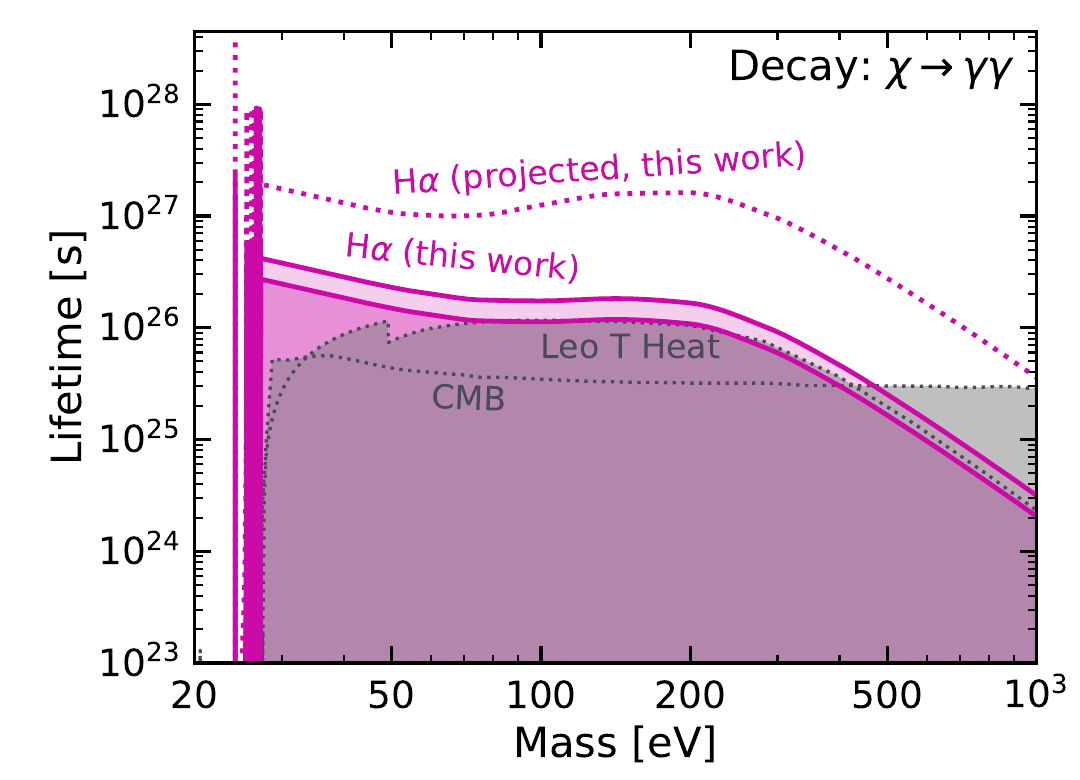}\\[4pt]
\includegraphics[width=0.49\textwidth]{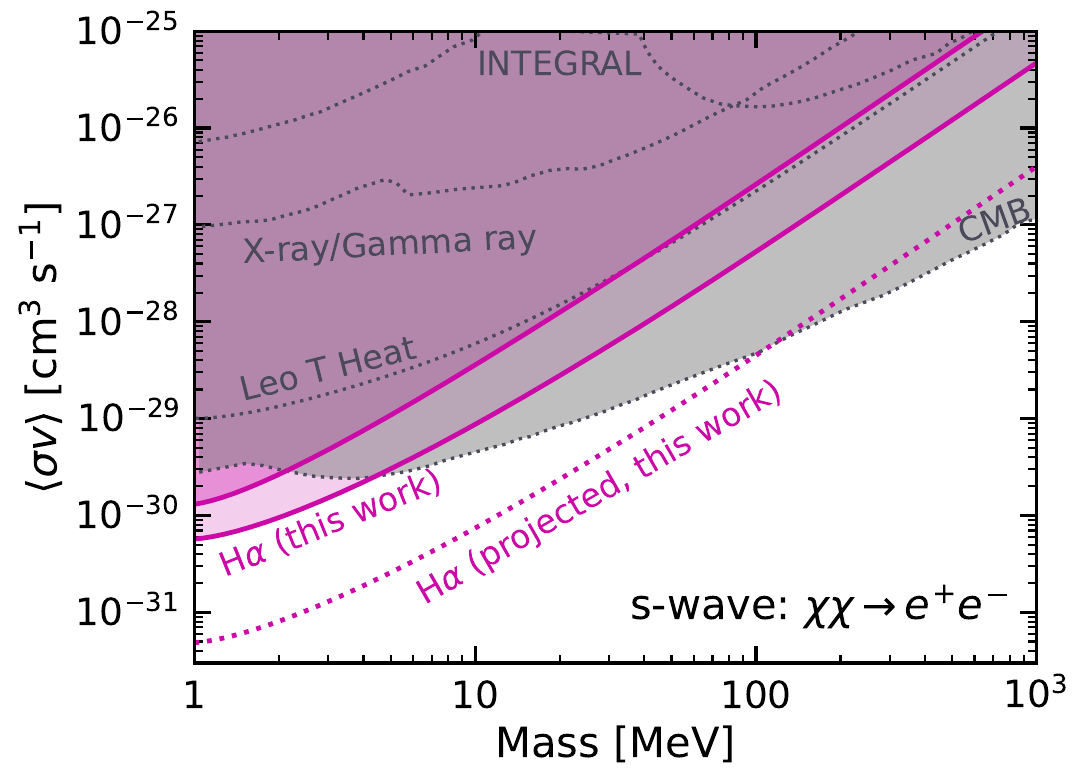}
\includegraphics[width=0.49\textwidth]{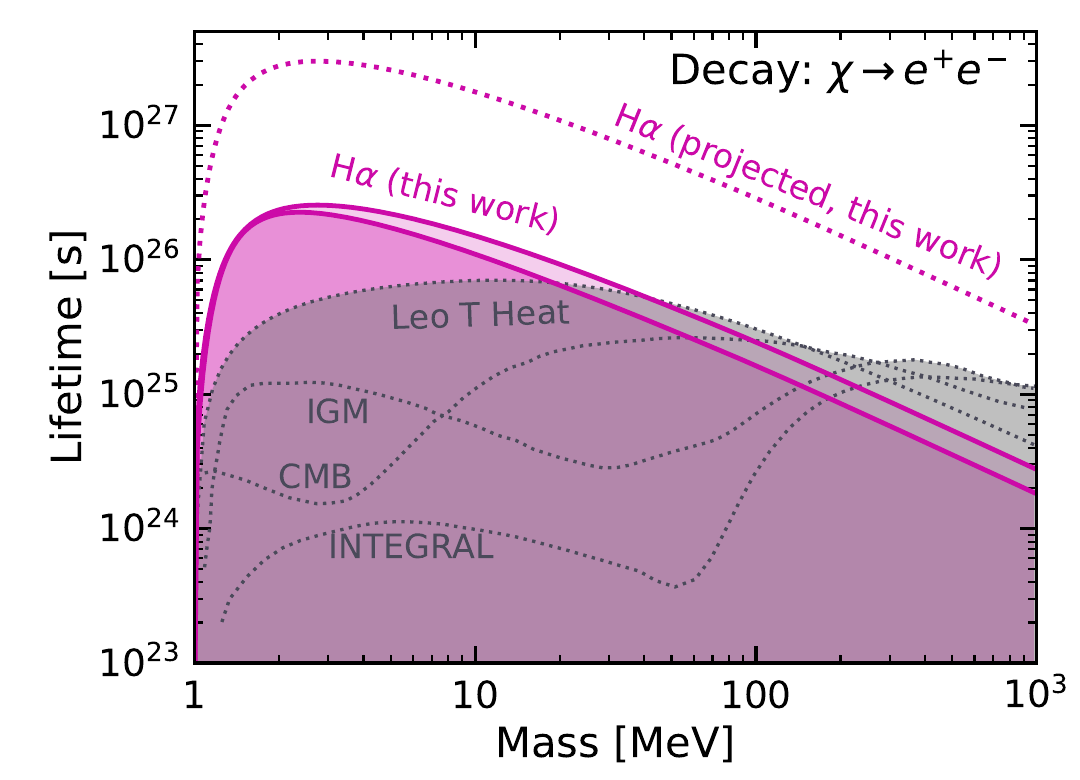}
\caption{95\%~C.L. limits on $s$-wave DM annihilation and decay from the non-observation of extended H$\alpha$ emission in Leo~T with MUSE/VLT (solid, shaded; more opaque shading for Burkert), and illustrative ELT/HARMONI projections (dotted). Top and middle rows show photon final states, zoomed on the Lyman-series resonances on a linear scale (left) and over the full mass range (right). The bottom row shows $e^\pm$ final states. Existing constraints are also shown (see text). Note the differing axes.}
\label{fig:modelindep}
\end{figure*}

Figure~\ref{fig:modelindep} shows the resulting 95\%~C.L. limits on $s$-wave DM annihilation and decay to $\gamma\gamma$ and $e^+e^-$. These update the limits of Ref.~\cite{Leane:2025ohu}, which included only the ionization channel, by adding excitation, as was derived (but only applied to axions) in Ref.~\cite{Leane:2026ezp}. Excitation opens sensitivity to photons below the H ionization threshold, where the limits are strongest on the Lyman-series resonances, and dominates at the smallest injection rates, where ionization has not reached equilibrium. For photons, we show existing lifetime limits in this mass range from the CMB \cite{Xu:2024vdn}, while for annihilation no model-independent limits exist in the below-ionization threshold parameter space we show, to the best of our knowledge. For photon final states, the limits are strongest near the ionization threshold and exceed the Leo T heating limit (this is the constraint from Ref.~\cite{Leane:2025ohu}, which updates the original Ref.~\cite{Wadekar:2021qae}). Above the ionization threshold, the excitation yield peaks at $E_\gamma \approx 100$~eV (Fig.~\ref{fig:yields}), which produces the bumps in the photon limits near $m_\chi \approx 200$~eV for decay and $m_\chi \approx 100$~eV for annihilation. The bumps are most pronounced in the ELT/HARMONI projections, where the smaller recombination equilibration factor suppresses the ionization contribution more than for MUSE/VLT. For electron final states, our $\Ha$ limits are strongest at a few MeV, where they give the leading annihilation and decay limits. The dominant uncertainty is the inner DM profile of Leo~T, which we bracket with the cored Burkert and cuspy NFW profiles. We also show limits from CMB anisotropies for annihilation~\cite{Slatyer:2015jla,Planck:2018vyg} and decay~\cite{Slatyer:2016qyl}, the thermal history of the intergalactic medium (IGM)~\cite{Liu:2020wqz}, INTEGRAL/SPI~\cite{Cirelli:2023tnx}, and a compilation of X-ray and soft gamma-ray searches~\cite{Essig:2013goa}. For INTEGRAL, we use the results of Ref.~\cite{Cirelli:2023tnx}, which builds on Refs.~\cite{Cirelli:2020bpc,Calore:2022pks}. As for PBHs, we do not show limits that depend on the uncertain transport of $e^\pm$ through the Galaxy~\cite{Boudaud:2016mos,DelaTorreLuque:2023olp,DelaTorreLuque:2023cef}.

\begin{figure}[t]
\centering
\includegraphics[width=\linewidth]{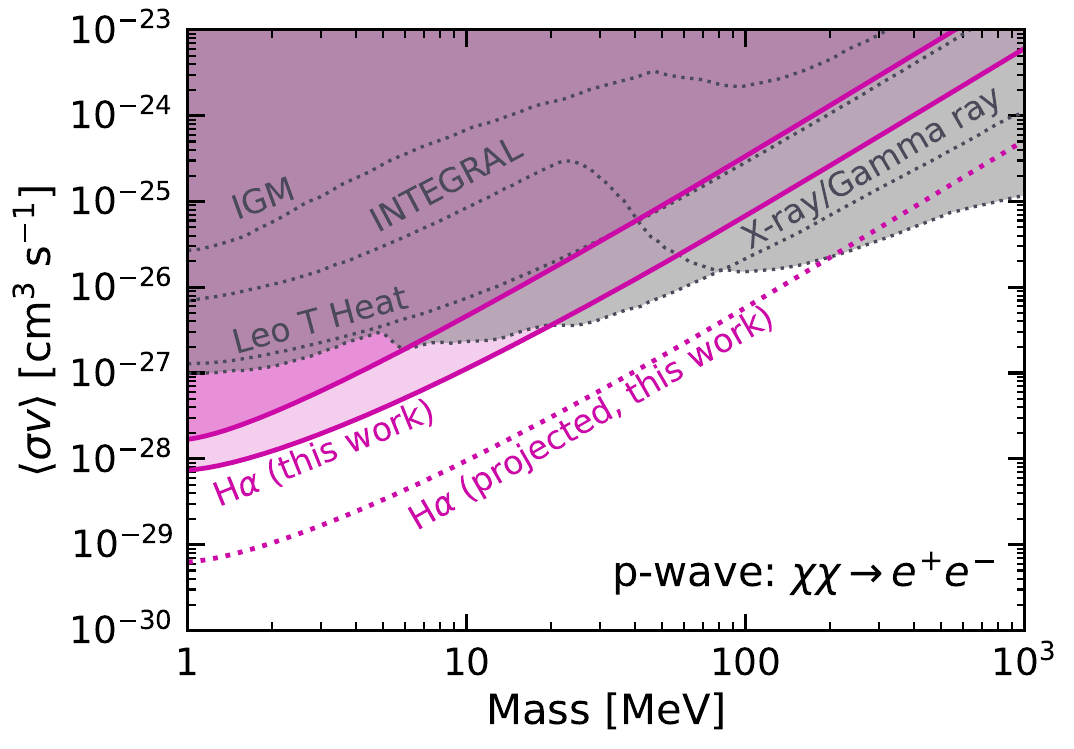}
\caption{95\%~C.L. limit on $p$-wave DM annihilation to $e^\pm$ (evaluated at $v_{\rm ref}$) from Leo~T H$\alpha$ non-observation, with line styles as in Fig.~\ref{fig:modelindep}.}
\label{fig:pwave}
\end{figure}

Figure~\ref{fig:pwave} shows our $p$-wave DM annihilation limit for $e^\pm$, which is the strongest limit from $\sim1-10$ MeV. We parameterize the cross section as $\langle \sigma v \rangle = \sigma_p \left(v/v_{\rm ref}\right)^2$, where $v$ is the relative speed of the annihilating particles and $v_{\rm ref} = 220~{\rm km\,s^{-1}}$ is a reference speed typical of the Milky Way, and we take $v \approx 19.3~{\rm km\,s^{-1}}$ for Leo~T~\cite{Leane:2025ohu}. Our limits on $\sigma_p$ are therefore weaker than the $s$-wave limits of Fig.~\ref{fig:modelindep} by $\left(v_{\rm ref}/v\right)^2 \approx 130$, for annihilation to photons as well as $e^\pm$. For photons, the only other constraint shown in the annihilation panels of Fig.~\ref{fig:modelindep} 
is from Leo~T heating, which probes the same system at the same velocity and so rescales by the same factor. We therefore do not show a separate figure for $p$-wave annihilation to photons. For electrons, several existing constraints probe different velocities and so scale differently. Milky Way limits are nearly unchanged, since $v \sim v_{\rm ref}$ there, while CMB limits are strongly suppressed, since DM velocities at recombination are far below $v_{\rm ref}$.

\section{Particle Dark Matter Models}
\label{sec:models}

We now apply the limits of Sec.~\ref{sec:modelindep} to specific models, through their partial widths into photons and electrons. Our three examples, sterile neutrinos, Higgs portal scalars, and dark photons, realize the three renormalizable portals through which a dark sector can couple to the SM, via the neutrino, Higgs, and hypercharge operators~\cite{Battaglieri:2017aum,Alexander:2016aln}. In each case the coupling must be tiny for the DM to be long-lived, so decays into photons and electrons are among the few ways to test it. Since these channels are subdominant in some models, our limits constrain the couplings rather than the total DM lifetime.

\subsection{Sterile Neutrinos}
\label{sec:models:sterile}

\begin{figure}[H]
    \centering
\begin{tikzpicture}[fd]
\begin{feynman}
  \vertex (a) at (0,0)   {};
  \vertex (v1) at (1.1,0);
  \vertex (v2) at (2.05,0.55);
  \vertex (f1) at (3.05,1.125);
  \vertex (f2) at (3.05,-0.025);
  \vertex (f3) at (2.10,-0.575);
  \diagram* {
    (a) -- [plain] (v1) -- [boson] (v2),
    (v2) -- [plain] (f1),
    (v2) -- [plain] (f2),
    (v1) -- [plain] (f3),
  };
  \node[below right=-1pt] at (0,0) {$\nu_s$};
  \node[above left] at ($(v1)!0.5!(v2)$) {$W^\pm$};
  \node[right] at (f1) {$e^\pm$};
  \node[right] at (f2) {$\nu_e/\bar\nu_e$};
  \node[right] at (f3) {$e^\mp$};
\end{feynman}
\end{tikzpicture}
\hfill
\begin{tikzpicture}[fd]
\begin{feynman}
  \vertex (a) at (0,0)   {};
  \vertex (v1) at (1.1,0);
  \vertex (v2) at (2.05,0.55);
  \vertex (f1) at (3.05,1.125);
  \vertex (f2) at (3.05,-0.025);
  \vertex (f3) at (2.10,-0.575);
  \diagram* {
    (a) -- [plain] (v1) -- [boson] (v2),
    (v2) -- [plain] (f1),
    (v2) -- [plain] (f2),
    (v1) -- [plain] (f3),
  };
  \node[below right=-1pt] at (0,0) {$\nu_s$};
  \node[above left] at ($(v1)!0.5!(v2)$) {$Z$};
  \node[right] at (f1) {$e^\pm$};
  \node[right] at (f2) {$e^\mp$};
  \node[right] at (f3) {$\nu_e/\bar\nu_e$};
\end{feynman}
\end{tikzpicture}
\caption{Charged and neutral current decays of sterile neutrino DM to the 3-body final state.}
  \label{Fig:Sterile nu decay - Feynman Diagrams}
\end{figure}
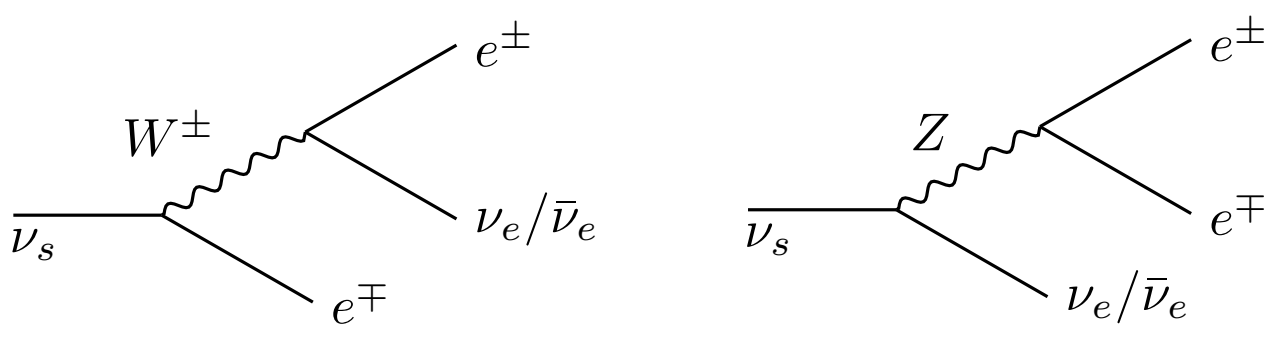

Neutrino masses are the one laboratory-established sign of physics beyond the SM, and the simplest explanation adds right-handed, or sterile, neutrinos. If one of these is light and long-lived, the particle can be the DM~\cite{Dodelson_1994,Shi:1998km,Asaka_2005,Drewes:2016upu,Boyarsky:2018tvu,Abazajian:2017tcc,Dasgupta:2021ies}. Its small mixing with active neutrinos makes it nearly invisible, but also lets it decay into photons or electrons, which is how it is usually searched for. Much work has focused on the keV scale, motivated in part by the reported 3.5~keV X-ray line~\cite{Bulbul:2014sua,Boyarsky:2014jta}, whose existence and DM interpretation remain debated~\cite{Dessert:2018qih,Dessert:2023fen}. We instead study the less explored MeV range. 
At MeV masses, heavy neutral leptons connect neutrino masses, baryogenesis, and the DM abundance~\cite{Abdullahi_2023,Bernal:2024kqx}, with mixing angles too small for collider searches, and are of interest for searches with upcoming MeV gamma-ray telescopes~\cite{Gola:2026wln,Fujisawa:2025yqi}.

\begin{figure}[t]
\centering
\includegraphics[width=0.49\textwidth, keepaspectratio]{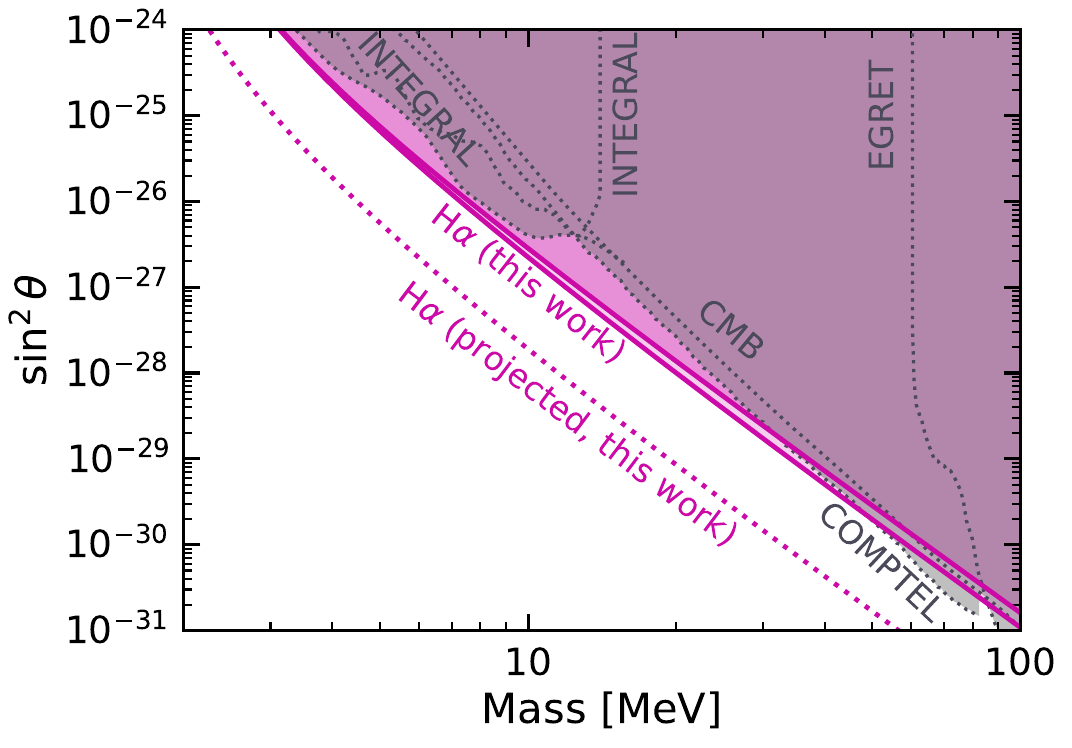}
\caption{95\%~C.L. limits on the sterile--active mixing angle $\sin^2 \theta$ as a function of sterile neutrino mass, from the decay to $e^+e^-\nu_e$ at MeV masses. Line styles as in Fig.~\ref{fig:modelindep}.
}
\label{fig:sterile}
\end{figure}

We consider a Majorana sterile neutrino $\nu_s$ of mass $m_s$ that mixes with $\nu_e$ with angle $\theta$, and remain agnostic about its production. The relevant process in our parameter space is therefore the three-body decay $\nu_s\to e^+e^-\nu_e$, as shown in Fig.~\ref{Fig:Sterile nu decay - Feynman Diagrams}. The decay process has width~\cite{Essig:2013goa, Bondarenko:2018ptm}
\begin{equation}
\Gamma_{ee\nu} \simeq \frac{C_e\,G_F^2}{96\pi^3}\,\sin^2\theta\, m_s^5 \, F_{ee}(y), \qquad y \equiv \frac{m_e}{m_s},
\label{eq:sterile_ee}
\end{equation}
where $C_e = g_L^2+g_R^2 \simeq0.59$, with
$g_L=\tfrac12+\sin^2\theta_W$ and $g_R=\sin^2\theta_W$, and $F_{ee}(y)$ is the finite electron-mass correction, given by \cite{Bondarenko:2018ptm}
\begin{align}
    F_{ee}(y) &= (1-14y^2-2y^4-12y^6)\sqrt{1-4y^2} \nonumber\\
 &+12y^4(y^4-1)L(y) \nonumber\\
&+ \frac{4g_Lg_R}{C_e}
\Bigl[ y^2(2+10y^2-12y^4)\sqrt{1-4y^2} \nonumber \\
&+6y^4(1-2y^2+2y^4)L(y) \Bigr], \quad \text{where} \\
L(y) &= \ln\!\left[
\frac{1-3y^2-(1-y^2)\sqrt{1-4y^2}}
     {y^2\bigl(1+\sqrt{1-4y^2}\bigr)}
\right] \nonumber.
\end{align}
The finite electron-mass correction is significant near the $e^\pm$ threshold and approaches unity as $m_s \gg m_e$. 

The $e^\pm$ share the available energy with the neutrino. We assign the neutrino its maximal energy, so that the $e^+e^-$ pair
carries the minimum energy allowed by three-body kinematics, $E_{\rm min} = (m_s^2 + (2m_e)^2)/ 2m_s$~\cite{PDG2016Kinematics}, and we split the pair's kinetic energy equally between the $e^+$ and $e^-$,
so that $dN_e/ dE_e = 2\,\delta\!\left(E_e - (E_{\rm min} - 2m_e)/2 \right).$ The dominant decay, $\nu_s\to3\nu$, is invisible, with branching ratio comparable to the three-body decay $\nu_s\to e^+e^-\nu_e$  above $2m_e$ \cite{Atre:2009rg}. The sterile neutrino lifetime remains far longer than the age of the Universe throughout the parameter space we consider.

Figure~\ref{fig:sterile} shows our $\Ha$ limits on sterile neutrino DM, which are strongest for part of the parameter space; the existing limits come from INTEGRAL~\cite{Calore:2022pks, Boyarsky:2007ge}, EGRET and COMPTEL~\cite{Essig:2013goa,Strong:2004de,Kappadath:1998}, and CMB energy injection~\cite{Slatyer:2016qyl,DeRomeri:2020wng}. ELT/HARMONI could extend this by an order of magnitude, giving leading sensitivity across the full mass range we consider.

\subsection{Higgs Portal Scalars}
\label{sec:models:higgs}

\begin{figure}[H]
\centering
\begin{tikzpicture}[fd, scale = 1.7]
\begin{feynman}
  \vertex (a) at (0,0);
  \vertex (x) at (1.0,0);
  \vertex (v) at (2.1,0);
  \vertex (em) at (3.1,0.575);
  \vertex (ep) at (3.1,-0.575);
  \diagram* {
    (a) -- [scalar] (x) -- [scalar] (v),
    (v) -- [fermion] (em),
    (ep) -- [fermion] (v),
  };
  \draw[line width=0.8pt] (x) ++(-0.09,-0.09) -- ++(0.18,0.18) (x) ++(-0.09,0.09) -- ++(0.18,-0.18);
  \node[above] at (0.5,0) {$S$};
  \node[above] at (1.55,0) {$H$};
  \node[right] at (em) {$e^-$};
  \node[right] at (ep) {$e^+$};
\end{feynman}
\end{tikzpicture}
\caption{Higgs portal scalar DM decay to $e^+ e^-$ via SM Higgs-electron Yukawa coupling.}
\label{fig:higgs FeynD}
\end{figure}
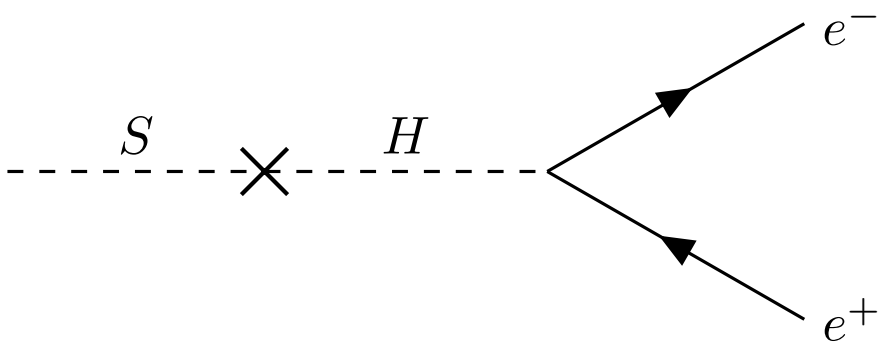

The Higgs boson is the only known fundamental scalar, and $H^\dagger H$ is the lowest-dimension gauge-invariant operator through which it can couple to a dark sector, making the Higgs portal one of the most generic links between DM and the SM~\cite{Arcadi:2019lka,Arcadi:2021mag}. A light scalar that mixes with the Higgs inherits its couplings, suppressed by the mixing angle, and so couples to SM fermions in proportion to their mass. Below the muon threshold it decays dominantly to $e^+e^-$, through the tiny electron Yukawa coupling, which makes MeV-scale Higgs portal scalars naturally long-lived and leaves astrophysical decay searches as one of the few probes of the minuscule mixing angles required. We consider a neutral CP-even scalar DM candidate $S$ of mass $m_S$ that mixes with the SM Higgs after electroweak symmetry breaking, with mixing angle $\theta$. This applies to the renormalizable interaction $SH^\dagger H$, and to $S^2H^\dagger H$ when $S$ has a nonzero vacuum expectation value~\cite{Robens:2015gla,Dev:2020jkh}. It does not apply to $S^2 H^\dagger H$ with $\langle S \rangle = 0$, since $S$ then does not mix with the Higgs and is stable under the resulting $\mathbb{Z}_2$ symmetry, so it can only be probed through annihilation, which is already heavily constrained for this model~\cite{Arcadi:2019lka}. For $2m_e<m_S<2m_\mu$, the dominant visible decay is $S\to e^+e^-$ through the electron Yukawa coupling (see Fig.~\ref{fig:higgs FeynD}), with width~\cite{Djouadi:2005gi,Krnjaic:2015mbs}
\begin{equation}
\Gamma_{ee} = \frac{G_F\,m_e^2}{4\sqrt2\,\pi}\,\sin^2\theta\,m_S\left(1-\frac{4m_e^2}{m_S^2}\right)^{3/2} \, .
\label{eq:higgs_width}
\end{equation}
As the scalar mass increases toward 1~GeV, muon and hadronic decay channels open. We include only the H$\alpha$ from the direct $S\to e^+e^-$ channel, and secondary electrons from these additional channels would strengthen our limits.

Figure~\ref{fig:higgs} shows our $\Ha$ limits on $\sin \theta$, together with existing limits recast from the decaying-DM lifetime limits of Sec.~\ref{sec:modelindep} with Eq.~\eqref{eq:higgs_width}. MUSE/VLT $\Ha$ observations of Leo~T give the strongest limits for $1\lesssim m_S\lesssim20$~MeV, and our updated Leo~T heating limits following Ref.~\cite{Leane:2025ohu} are strongest for $20\lesssim m_S\lesssim100$~MeV (see original Ref.~\cite{Wadekar:2021qae}). ELT/HARMONI could extend the H$\alpha$ limits to lead across the full range. For INTEGRAL, we use Ref.~\cite{Cirelli:2023tnx},  which compares the predicted signal
directly with the measured flux without fitting an astrophysical
background (see also Refs.~\cite{Nguyen:2024kwy, Calore:2022pks} for limits with differing fitted backgrounds). See Refs.~\cite{Koechler:2026pnz, Nguyen:2025tkl} for additional searches subject to $e^\pm$ transport uncertainties.

\begin{figure}[t]
\centering
\includegraphics[width=\columnwidth, keepaspectratio]{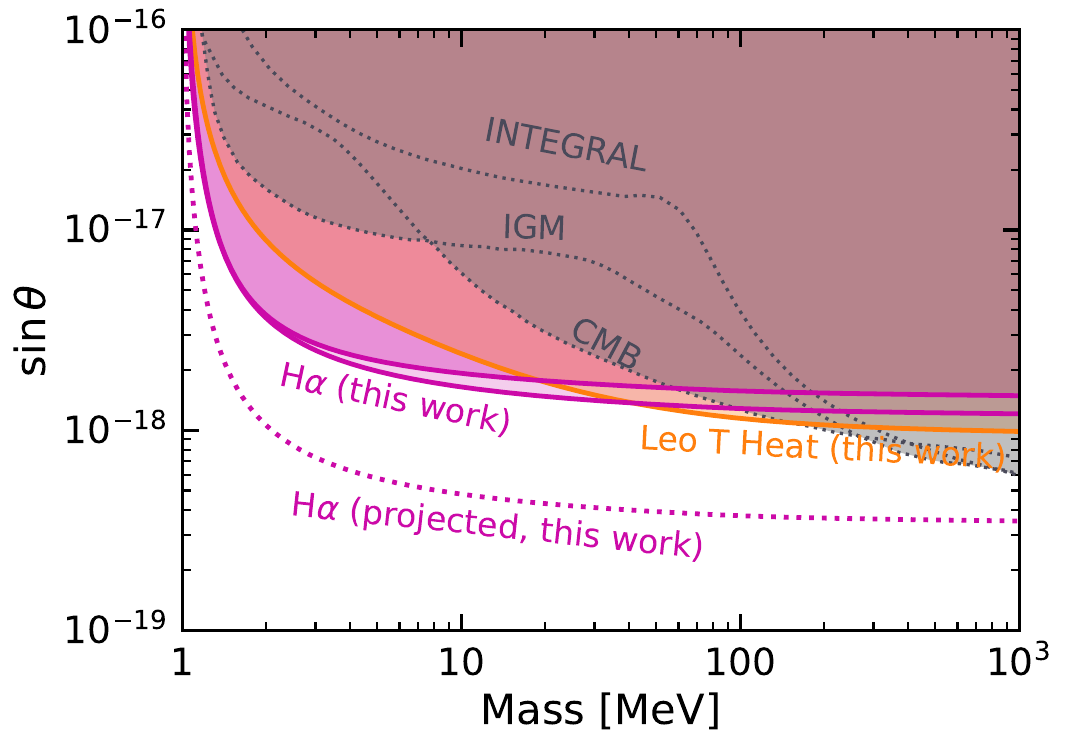}
\caption{95\%~C.L. limits on the mixing angle $\sin\theta$ between Higgs-portal scalar DM and the SM Higgs. MUSE/VLT H$\alpha$ limits are shown for NFW and Burkert profiles, and our updated Leo~T heating limits assume Burkert. Line styles as in Fig.~\ref{fig:modelindep}.}
\label{fig:higgs}
\label{fig:higgs}
\end{figure}

\subsection{Dark Photons}
\label{sec:models:darkphoton}

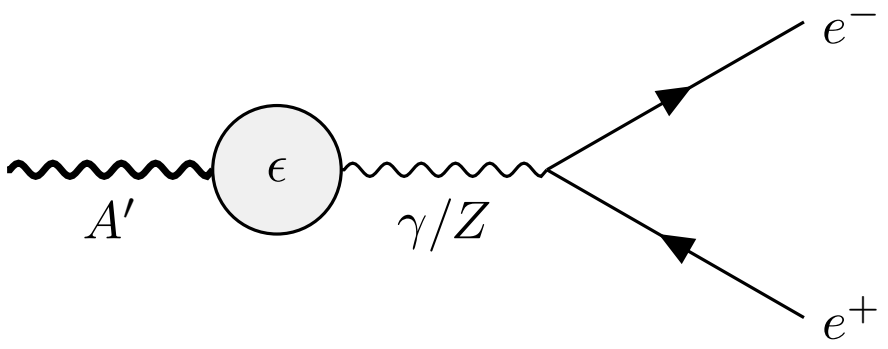
\begin{figure}[h]
\centering
\begin{tikzpicture}[fd, scale = 1.7]
\begin{feynman}
  \vertex (a) at (0,0);
  \vertex (b1) at (0.8,0);
  \vertex (b2) at (1.3,0);
  \vertex (v) at (2.1,0);
  \vertex (em) at (3.1,0.575);
  \vertex (ep) at (3.1,-0.575);
  \diagram* {
    (a) -- [boson, line width=1.3pt] (b1),
    (b2) -- [boson] (v),
    (v) -- [fermion] (em),
    (ep) -- [fermion] (v),
  };
  \draw[fill=gray!12] (1.05,0) circle (0.25) node {$\epsilon$};
  \node[below=2pt] at (0.4,0) {$A'$};
  \node[below=2pt] at (1.7,0) {$\gamma/Z$};
  \node[right] at (em) {$e^-$};
  \node[right] at (ep) {$e^+$};
\end{feynman}
\end{tikzpicture}
\caption{Dark photon DM decay to fermions through kinetic mixing with the SM neutral gauge bosons.}
\label{fig:DPDM FeynD}
\end{figure}

A new $U(1)$ gauge boson $A'$, the dark photon, is among the simplest extensions of the SM. It can couple to hypercharge through the renormalizable kinetic-mixing operator $\frac{\epsilon}{2\cos\theta_W}F'_{\mu\nu}B^{\mu\nu}$, which is allowed at tree level and is in any case generated by loops of heavy particles charged under both groups~\cite{Holdom:1985ag}. Its mass $m_{A'}$ can arise from a dark Higgs or St\"uckelberg mechanism. A massive dark photon produced non-thermally in the early Universe can be the DM; see Refs.~\cite{Fabbrichesi:2020wbt,Caputo:2021eaa,Caputo:2026pdw,Berlin:2024pzi} for reviews. Large $\epsilon$ was historically considered more natural~\cite{Dienes:1996zr}, but much smaller values are theoretically reasonable~\cite{Gherghetta:2019coi,Benakli:2020vci}. Hidden $U(1)$s arise frequently in string constructions, where the lower bound on $\epsilon$ can be as small as $10^{-29}$--$10^{-28}$~\cite{Hebecker:2023xpg}.

For $2m_e\le m_{A'}<2m_\mu$, dark photon DM decays dominantly to $e^+e^-$ (Fig.~\ref{fig:DPDM FeynD}), with width~\cite{Fabbrichesi:2020wbt}
\begin{equation}
\Gamma_{ee} = \frac{\alpha\,\epsilon^2 m_{A'}}{3}\left(1+\frac{2m_e^2}{m_{A'}^2}\right)\sqrt{1-\frac{4m_e^2}{m_{A'}^2}} \, .
\label{eq:dp_width}
\end{equation}
The dark photon is therefore long-lived enough to be the DM only for extremely small $\epsilon$, far below the reach of laboratory searches, making astrophysical decay searches the main probe of this regime. The decay to three photons is subdominant in this mass range~\cite{McDermott_2018,Kouvaris:2016ltf,1993ZPhyC..60..175G,DeRocco:2019njg}. As in the case of Higgs portal scalars, muon and hadronic channels open as $m_{A'}$ increases toward 1~GeV, and their secondary electrons can strengthen our limits.

\begin{figure}[t]
\centering
\includegraphics[width=\columnwidth, keepaspectratio]{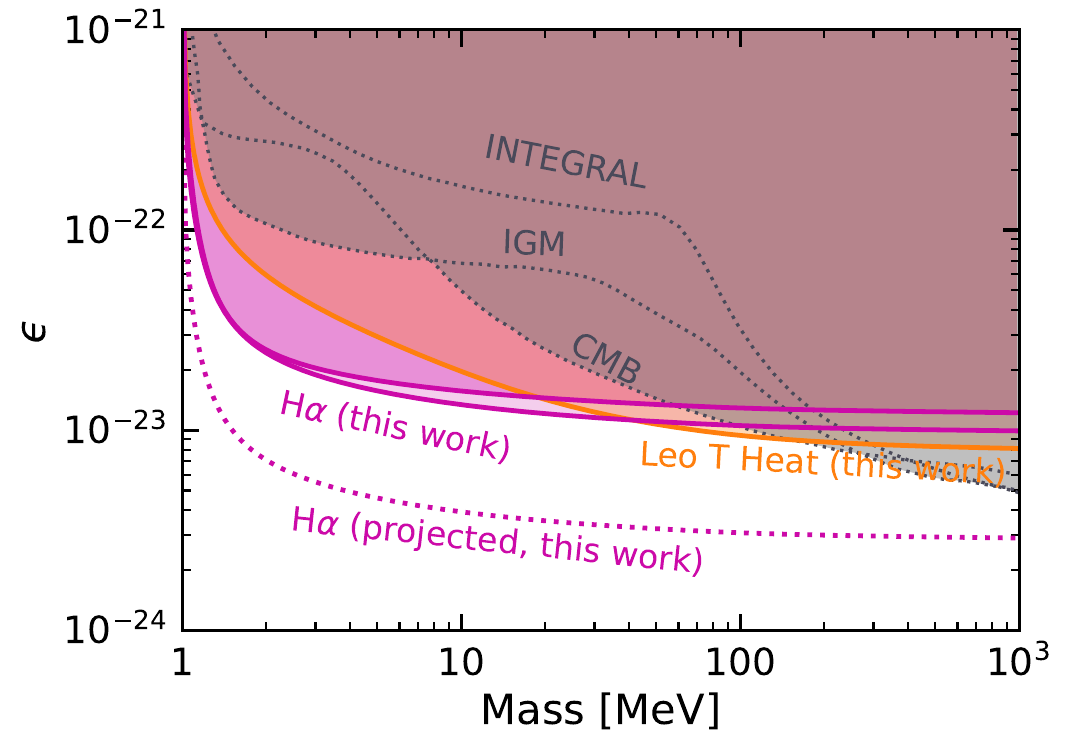}
\caption{95\%~C.L. limits on the kinetic mixing $\epsilon$ of dark photon DM. MUSE/VLT H$\alpha$ limits are shown for NFW and Burkert profiles, and our updated Leo~T heating limits assume Burkert. Line styles as in Fig.~\ref{fig:modelindep}.}
\label{fig:darkphoton}
\end{figure}

Figure~\ref{fig:darkphoton} shows our $\Ha$ limits on $\epsilon$, together with existing limits recast from the decaying-DM lifetime limits of Sec.~\ref{sec:modelindep} with Eq.~\eqref{eq:dp_width}. MUSE/VLT $\Ha$ observations of Leo~T give the strongest limits for $1\lesssim m_{A'}\lesssim20$~MeV, and our updated Leo~T heating limits following Ref.~\cite{Leane:2025ohu} are strongest for $20\lesssim m_{A'}\lesssim100$~MeV (see also Ref.~\cite{Wadekar:2021qae}). ELT/HARMONI could probe even smaller kinetic mixings.

\section{Summary and Outlook}
\label{sec:summary}

Evaporating PBHs and many sub-GeV particle DM candidates produce photons and electrons below the X-ray band or in the MeV gap between X-ray and gamma-ray telescopes, where existing constraints rest on only a few probes. We have used the neutral gas of the quiescent dwarf galaxy Leo~T as a detector for this energy. Photons and electrons that excite or ionize hydrogen produce H$\alpha$ at a fixed optical wavelength, so a single line measurement applies broadly to a range of sources, with the DM model entering only through the injected spectrum. Building on Refs.~\cite{Leane:2025ohu,Leane:2026ezp}, we applied this approach to the spectra of evaporating PBHs, to model-independent sub-GeV DM annihilation and decay, and to DM coupled through the three renormalizable portals.

Applying this framework to MUSE/VLT $\Ha$ observations of Leo~T, we exclude evaporating PBHs as all of the DM for $M_{\rm PBH}\lesssim1.1\times10^{17}$~g, testing the lower edge of the asteroid-mass window with systematics independent of existing searches, and set the strongest limits on $f_{\rm PBH}$ for $\sim 10^{15}\lesssim M_{\rm PBH}\lesssim 10^{17}$~g. For particle DM, we updated the model-independent limits on annihilation and decay to include excitation, which opens sensitivity on the Lyman-series resonances below the ionization threshold, and found leading annihilation and decay limits for electron final states at a few MeV. Together with updated Leo~T heating constraints, which are complementary at higher masses, these give leading sensitivity to all three renormalizable portals, sterile neutrinos, Higgs portal scalars, and dark photons, in parts of the MeV range.

The reach of this approach can grow substantially. Our illustrative ELT/HARMONI projections indicate up to an order of magnitude improvement from deeper spectroscopy of multiple dwarfs, extending the sensitivity to PBHs as all of the DM to $M_{\rm PBH}\simeq1.5\times10^{17}$~g. Dwarf galaxy discovery is accelerating, with DESI, Rubin/LSST, and Subaru Hyper Suprime-Cam expected to find many new Milky Way satellites and nearby dwarfs~\cite{DESI:2016fyo,LSSTDESC:2025hol,Mutlu_Pakdil_2021}, some of which may be as quiescent and gas-rich as Leo~T. Stacking such targets, and using other hydrogen transitions such as higher Balmer and infrared lines, would improve sensitivity and help distinguish a DM signal, whose line ratios and spatial morphology would differ from astrophysical emission.

Since the H$\alpha$ yields depend only on the injected photon and electron spectra, our framework applies directly to other energy-injection scenarios, including DM with excited states, millicharged DM, dark baryons, and macroscopic candidates such as quark nuggets and Q-balls. For PBHs, it can be extended to spinning black holes, extended mass functions, and lighter PBHs stabilized by the memory-burden effect~\cite{Dvali:2020wqi,Alexandre:2024nuo}. Accreting intermediate-mass PBHs also produce H$\alpha$ through radiation from their accretion flows, and with realistic modeling of the flow and observations of larger dwarfs, this could become a competitive probe as well. The quiet glow of hydrogen in nearby dwarf galaxies therefore offers a broad and powerful route to testing DM.

\section*{Acknowledgments} 
We thank Ian Holst, Giuseppe Lucente, Tracy Slatyer, and Linda Xu for helpful discussions. Claude was used to assist in generating Fig. 1 and the Feynman diagrams, both based on hand-drawn sketches. RKL and GS are supported by the U.S. Department of Energy under Contract DE-AC02-76SF00515.

\newpage

\appendix

\section{Atomic Inputs to the H$\alpha$ Yields}
\label{app:yields}

Here we give the atomic inputs to the cascade probabilities and excitation cross sections entering Eq.~\eqref{eq:PHa_avg}, following Ref.~\cite{Leane:2026ezp}.

An H atom excited to a state $i=n\ell$ decays radiatively to lower states. We define $P_{\rm H\alpha}(i)$ as the probability that the cascade from $i$ contains a $3\to2$ (H$\alpha$) transition, which we obtain recursively as
\begin{equation}
P_{\rm H\alpha}(i) = \sum_{f<i} B_{if}\Big[\delta_{n_i,3}\,\delta_{n_f,2} + \big(1-\delta_{n_i,3}\,\delta_{n_f,2}\big)\,P_{\rm H\alpha}(f)\Big] ,
\label{eq:PHa_recursion}
\end{equation}
with $P_{\rm H\alpha}(i)=0$ for $n_i\le2$. The first term counts direct $3\to2$ decays, and the second follows the cascade through the daughter state $f$. The effective branching fraction is
\begin{equation}
B_{if} = \frac{A_{i\to f}\,(1-\delta_{f,1s})}{\sum_{f'<i} A_{i\to f'}\,(1-\delta_{f',1s})} ,
\label{eq:branching}
\end{equation}
where $A_{i\to f}$ are the Einstein coefficients for electric-dipole transitions~\cite{NIST_ASD}. The factor $(1-\delta_{f,1s})$ removes Lyman decays $np\to1s$. The Leo~T gas is optically thick to these photons, which lie below the H and He ionization thresholds, so they are resonantly reabsorbed rather than escaping, ionizing, or heating the gas. Each $np$ excitation with $n \geq 3$ is therefore recycled until it decays through a non-Lyman channel, analogous to Case-B recombination.

A projectile $k\in\{\gamma,e\}$ of energy $E_k$ excites H from $1s$ to $n\ell$ with cross section $\sigma^k_{1s\to n\ell}(E_k)$. Photoexcitation obeys electric-dipole selection rules and populates only $np$ states, with
\begin{equation}
\sigma^\gamma_{1s\to n\ell}(E_\gamma) = \frac{2\pi^2\alpha}{m_e}\, f_{1s\to n\ell}\, \phi_{1s\to n\ell}(E_\gamma) ,
\label{eq:sigma_photo}
\end{equation}
where $\alpha$ is the fine-structure constant, $m_e$ the electron mass, $f_{1s\to n\ell}$ the oscillator strength~\cite{NIST_ASD}, and $\phi_{1s\to n\ell}$ the normalized line profile. We take $\phi$ to be a Voigt profile, the convolution of the natural Lorentzian line shape with Doppler broadening from the thermal motion of the gas~\cite{draine2011physics}. A full Kramers--Heisenberg treatment could modify the cross section far from line center~\cite{Lee_2003,Lee_2004}. Electron impact can populate a broader set of $\ell$ states, for which we take $\sigma^e_{1s\to n\ell}(E_e)$ from the convergent close-coupling database~\cite{CCCDatabase}. These cross sections, together with Eqs.~\eqref{eq:PHa_recursion} and~\eqref{eq:branching}, determine the state-averaged H$\alpha$ probability $P^k_{\rm H\alpha}(E_k)$ of Eq.~\eqref{eq:PHa_avg}.

\section{Recombination Equilibration}
\label{app:feq}

Ionization produces H$\alpha$ only once the resulting H$^+$ recombines. DM-induced ionizations raise the free-electron density as
\begin{equation}
\frac{dn_e}{dt} = \Gamma_{\rm ion}\, n_{\rm H} - \alpha_B\, n_e^2 ,
\end{equation}
where we conservatively neglect ambient free electrons, which would shorten the equilibration time. Starting from $n_e=0$, the recombination rate $\alpha_B n_e^2$ reaches a fraction
\begin{equation}
f_{\rm eq} = \tanh^2\!\Big(t_q\sqrt{\Gamma_{\rm ion}\, n_{\rm H}\, \alpha_B}\Big)\leq1
\label{eq:feq}
\end{equation}
of its equilibrium value $\Gamma_{\rm ion} n_{\rm H}$ after the quiescent time $t_q$. The DM-induced ionization rate per H atom, averaged over the aperture column, follows from the ionization yields as
\begin{equation}
\Gamma_{\rm ion} = \frac{4\pi}{\Omega_A N_{\rm H}}\,\frac{F^{\rm ion}_{\rm H\alpha}[A]}{f_{\rm H\alpha}E_{\rm H\alpha}} ,
\end{equation}
where $F^{\rm ion}_{\rm H\alpha}[A]$ is the flux of Eq.~\eqref{eq:factorized} with $\mathcal{Y}_k$ replaced by $f^{\rm H\alpha}_{{\rm ion},k}$, i.e.\ the H$\alpha$ flux from the ionization channel before applying $f_{\rm eq}$. Here $\Omega_A$ is the solid angle of the aperture, and $N_{\rm H}=n_{\rm H}L_{\rm depth}$ is the H column, with $n_{\rm H}$ the average H density in the aperture and $L_{\rm depth}$ the line-of-sight depth of the gas core. Dividing by $f_{\rm H\alpha}E_{\rm H\alpha}$ converts the H$\alpha$ power from the ionization channel back into the number of ionizations.

Since $\Gamma_{\rm ion}$ scales with the DM injection rate, we evaluate $f_{\rm eq}$ self-consistently at each injection rate, and solve for the rate at which the combined $\Ha$ flux from excitation and ionization saturates the observational limit. The factor approaches unity at large injection rates and is smallest at the edge of the excluded region. As a benchmark, for Leo T, if ionization alone saturated the limit we would find $f_{\rm eq}\simeq0.45$ for MUSE/VLT and $f_{\rm eq}\simeq0.13$ for the ELT/HARMONI projection. Including excitation lowers the injection rate needed to reach the limit, so these values are upper bounds on $f_{\rm eq}$ along the exclusion boundary.

\section{Leo T and MUSE/VLT Inputs}
\label{app:inputs}

Leo~T is a faint, gas-rich, DM-dominated dwarf galaxy at a distance of approximately 420~kpc, beyond the Milky Way virial radius~\cite{Irwin:2007jz,Adams_2018}. Its neutral gas comprises a cold and a warm neutral medium; we conservatively restrict our analysis to the WNM, which dominates the volume and whose properties are better constrained. We model the WNM core as a sphere of radius $R=350$~pc. Leo~T has negligible present-day star formation, and MUSE spectroscopy finds no extended H$\alpha$ emission down to very low surface brightness~\cite{Vaz_2023}, making it an especially clean target.

The MUSE Wide Field Mode has a $1'\times1'$ field of view, corresponding at the distance of Leo~T to a square aperture of half-side $61$~pc centered on the galaxy. Following Refs.~\cite{Leane:2025ohu,Leane:2026ezp}, we take the average in-aperture gas density $\rho_{\rm gas}\approx2.4\times10^{-25}~{\rm g\,cm^{-3}}$, characteristic photon path length $\ell_{\rm gas}\simeq101$~pc, H and He mass fractions $w_{\rm H}=0.75$ and $w_{\rm He}=0.25$, and ionization fraction $x_e=0.01$ for the electron energy-deposition fractions. A smaller $x_e$ would increase the energy deposited into H ionization and excitation, making this choice conservative.

For the recombination equilibration of Appendix~\ref{app:feq}, we take $n_{\rm H}\simeq0.1~{\rm cm^{-3}}$ and $L_{\rm depth}\simeq700$~pc, so that $N_{\rm H}\simeq2\times10^{20}~{\rm cm^{-2}}$, evaluate $\alpha_B$ at the conservative WNM temperature of $7552$~K~\cite{1989agna.book.....O,2022MNRAS.510.2797P,RydenPogge2021_IISM}, and take $t_q\simeq50$~Myr, the effective duration of the quiescent conditions in Leo~T~\cite{Leane:2025ohu}.

\begin{table}[t]
\centering
\caption{$J$- and $D$-factors for the MUSE aperture and the full WNM core of Leo~T, for the NFW and Burkert profiles. 
}
\label{tab:JD}
\begin{tabular}{lcc}
\toprule
 & NFW & Burkert \\
\midrule
$J[A]$ (GeV$^2$\,cm$^{-5}$) & $1.33\times10^{16}$ & $2.03\times10^{15}$ \\
$J[{\rm core}]$ (GeV$^2$\,cm$^{-5}$) & $2.31\times10^{16}$ & $1.88\times10^{16}$ \\
$D[A]$ (GeV\,cm$^{-2}$) & $8.90\times10^{14}$ & $5.81\times10^{14}$ \\
$D[{\rm core}]$ (GeV\,cm$^{-2}$) & $5.28\times10^{15}$ & $7.40\times10^{15}$\\
\bottomrule
\end{tabular}
\end{table}

The DM distribution of Leo~T is constrained by H\,\textsc{i} kinematics, but its inner slope is uncertain. We therefore show results for a cuspy NFW profile~\cite{Navarro:1995iw,Navarro:1996gj},
\begin{equation}
\rho_{\rm NFW}(r) = \frac{\rho_s}{\left(\frac{r}{r_s}\right)\left(1+\frac{r}{r_s}\right)^2} ,
\label{eq:nfw}
\end{equation}
with $\rho_s=2.9~{\rm GeV\,cm^{-3}}$ and $r_s=350$~pc, and a cored Burkert profile~\cite{Burkert:1995yz},
\begin{equation}
\rho_{\rm Bur}(r) = \frac{\rho_0}{\left(1+\frac{r}{r_0}\right)\left[1+\left(\frac{r}{r_0}\right)^2\right]} ,
\label{eq:burkert}
\end{equation}
with $\rho_0=5.4~{\rm GeV\,cm^{-3}}$ and $r_0=400$~pc, both following Ref.~\cite{Leane:2025ohu}. The resulting $J$- and $D$-factors are listed in Table~\ref{tab:JD}.

\section{Electron Transport in Leo~T}
\label{app:transport}

Here we summarize the two-zone transport model of Ref.~\cite{Leane:2025ohu}, which gives the fraction $F_A(E_e)$ of injected $e^\pm$ power that is deposited collisionally within the aperture. We divide the WNM core into the aperture column $A$ and its complement $B$, and treat the region outside the core, $C$, as an exit region only.

Electrons random-walk on magnetic turbulence with Alfv\'en speed $v_A$ and coherence length $L_{\rm coh}$, giving a diffusion coefficient
\begin{equation}
v_A = \frac{B}{\sqrt{4\pi\rho_{\rm ion}}}, \qquad K = \frac{1}{3}\,v_A L_{\rm coh},
\end{equation}
where $B$ is the magnetic field and $\rho_{\rm ion}$ the ion mass density. The rate of diffusive escape from zone $X$ into a neighboring zone $Y$ is
\begin{equation}
\Gamma^{\rm esc}_{X\to Y} = \frac{\pi^2 K}{\ell^2_{X\to Y}},
\end{equation}
where $\ell_{X\to Y}$ is the distance to the zone boundary. Within each zone, the collisional and radiative energy-loss rates are
\begin{align}
\Gamma^{\rm dep}_X(E_e) &= \frac{c}{E_e}\sum_{i} \rho_{i,X}\, S^{\rm coll}_i(E_e), \\
\Gamma^{\rm rad}_X(E_e) &= \frac{c}{E_e}\sum_{i} \rho_{i,X}\, S^{\rm rad}_i(E_e) + \Gamma^{\rm IC+syn}_X(E_e),
\end{align}
where $E_e$ and $c$ are the electron kinetic energy and the speed of light, $\rho_{i,X}$ is the mass density of species $i$ in zone $X$, and $S_i$ are the mass stopping powers~\cite{NIST_SRD124_Landing}. Only collisional losses produce ionization and excitation, while radiative losses carry energy out of the gas. With $\Gamma^{\rm tot}_X = \Gamma^{\rm dep}_X + \Gamma^{\rm rad}_X$, the fraction of electrons born in $B$ that reach $A$ is
\begin{equation}
r_B(E_e) = \frac{\Gamma^{\rm esc}_{B\to A}}{\Gamma^{\rm tot}_B(E_e) + \Gamma^{\rm esc}_{B\to A} + \Gamma^{\rm esc}_{B\to C}},
\end{equation}
and the probability that an electron in $A$ deposits its energy there, accounting for returns from $B$, is
\begin{equation}
P_{A\to A}(E_e) = \frac{\Gamma^{\rm dep}_A(E_e)}{\Gamma^{\rm tot}_A(E_e) + \Gamma^{\rm esc}_{A\to B}\left[1 - r_B(E_e)\right]},
\end{equation}
where escape directly from $A$ to $C$ is negligible. The deposited fraction is then
\begin{equation}
F_A(E_e) = \left[f_A + (1-f_A)\, r_B(E_e)\right] P_{A\to A}(E_e),
\end{equation}
where $f_A$ is the fraction of $e^\pm$ injected within $A$, equal to $D[A]/D[{\rm core}]$ for decay and PBHs and to $J[A]/J[{\rm core}]$ for annihilation (Table~\ref{tab:JD}). At low energies collisional losses dominate, so $P_{A\to A}\to1$, $r_B\to0$, and $F_A\to f_A$, the local-deposition limit. At high energies electrons escape or lose their energy radiatively before depositing it, and $F_A$ falls.

We apply $F_A$ only to injected $e^\pm$. The photoelectrons released by absorbed photons, Eq.~\eqref{eq:secondary}, are assumed to deposit their energy locally, which holds at the energies relevant for our particle DM photon limits. For MeV photons this overestimates their contribution, but the PBH signal is dominated by directly emitted $e^\pm$ (Sec.~\ref{sec:pbh}).

For Leo~T we take a uniform field $B=1~\mu$G, $L_{\rm coh}=50$~pc, and the ion density of Ref.~\cite{Leane:2025ohu}. For the aperture we conservatively take $\ell_{A\to B} = \frac{a}{\sqrt{2}} \simeq 43$~pc, where $a = 61$~pc is the aperture half-side. For electrons born in $B$ we use DM-weighted harmonic-mean distances to the zone boundaries, giving $\ell_{B\to A}=60$ (70)~pc and $\ell_{B\to C}=125$ (100)~pc for decay with the NFW (Burkert) profile, and $\ell_{B\to A}=45$ (60)~pc and $\ell_{B\to C}=175$ (115)~pc for annihilation. Smaller coherence lengths, as may be realistic in dwarf galaxies, would increase $F_A$.

\bibliography{main}
\bibliographystyle{apsrev4-2}

\end{document}